\pdfoutput=1
\documentclass{article}

\usepackage{arxiv}
\usepackage{float}

\usepackage{setspace}   
\usepackage{times} 

\usepackage[utf8]{inputenc}
\usepackage[T1]{fontenc}

\usepackage{amsmath,amssymb,mathtools,bm}
\usepackage{graphicx}
\usepackage{booktabs}
\usepackage{array}
\usepackage{tabularx}
\usepackage{adjustbox}
\usepackage{siunitx}
\usepackage{xspace}
\usepackage{microtype}
\usepackage[numbers,sort&compress]{natbib}
\usepackage{hyperref}
\usepackage{url}
\usepackage[nameinlink,noabbrev]{cleveref}

\crefname{figure}{Figure}{Figures}
\crefname{table}{Table}{Tables}
\crefname{section}{}{}
\crefname{subsection}{Section}{Sections}
\crefname{equation}{Equation}{Equations}

\usepackage[font=scriptsize]{caption}
\hypersetup{
pdftitle={Engineering softness and anisotropy in fiber-reinforced composites: From fabrication to modeling},
pdfsubject={cond-mat.mtrl-sci},
pdfauthor={Simon Wiesheier, Ellen Kuhl, Paul Steinmann, Miguel Angel Moreno-Mateos},
pdfkeywords={Soft composites, Fiber reinforcement, Anisotropic hyperelasticity, Digital image correlation, Finite-element model updating, Data-driven constitutive modeling},
colorlinks=true,
linkcolor=blue,
filecolor=magenta,
urlcolor=black,
citecolor=blue,
}

\graphicspath{{figures/}}
\newcommand{\vct}[1]{\bm{#1}}
\newcommand{\F}{\vct{F}}
\newcommand{\Hh}{\vct{H}}
\newcommand{\I}{\vct{I}}
\newcommand{\Ftwo}{\F_{2\mathrm D}}
\newcommand{\avec}{\vct{a}_0}
\newcommand{\bvec}{\vct{b}_0}
\newcommand{\degc}{\ensuremath{^{\circ}}\xspace}

\newcommand{\suppsection}[1]{\section*{#1}\addcontentsline{toc}{subsection}{#1}}
\newcommand{\stablecaption}[1]{\refstepcounter{table}\noindent\textbf{Supplementary Table~\thetable\ |} #1\par}

\begin{document}

\title{Engineering softness and anisotropy in fiber-reinforced composites: From fabrication to modeling}
\renewcommand{\shorttitle}{Engineering softness and anisotropy in fiber-reinforced composites}
\date{December 27, 2026}

\author{
    \href{https://orcid.org/0009-0008-9625-3446}{\includegraphics[scale=0.06]{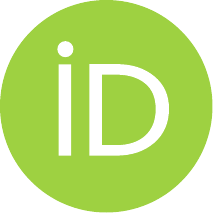}\hspace{1mm}Simon Wiesheier} \\
	Institute of Applied Mechanics\\
	Friedrich-Alexander-Universität Erlangen–Nürnberg\\
	91058, Erlangen, Germany\\
    \And
	\href{https://orcid.org/0000-0002-6283-935X}{\includegraphics[scale=0.06]{orcid.pdf}\hspace{1mm}Ellen Kuhl} \\
	Department of Mechanical Engineering\\
	Stanford University\\
	318 Campus Drive, United States\\
	Institute of Applied Mechanics\\
	Friedrich-Alexander-Universität Erlangen–Nürnberg\\
	91058, Erlangen, Germany\\
    \And
    \href{https://orcid.org/0000-0003-1490-947X}{\includegraphics[scale=0.06]{orcid.pdf}\hspace{1mm}Paul Steinmann} \\
	Institute of Applied Mechanics\\
	Friedrich-Alexander-Universität Erlangen–Nürnberg\\
	91058, Erlangen, Germany\\
	Glasgow Computational Engineering Centre\\
	University of Glasgow\\
	G12 8QQ, United Kingdom\\
	\And
	\href{https://orcid.org/0000-0002-3476-2180}{\includegraphics[scale=0.06]{orcid.pdf}\hspace{1mm}Miguel Angel Moreno-Mateos}\thanks{Corresponding author: miguel.moreno@fau.de} \\
	Institute of Applied Mechanics\\
	Friedrich-Alexander-Universität Erlangen–Nürnberg\\
	91058, Erlangen, Germany\\
	\texttt{miguel.moreno@fau.de} \\
}

\maketitle

\begin{abstract}
Fiber-reinforced composites that combine large deformability with directional mechanical support open new opportunities in soft robotics, shape-morphing structures, and biomedical devices. Here we explore two strategies to engineer softness and anisotropy through distinct load-transfer mechanisms: compliant reinforcement and stiff reinforcement. In composites with compliant reinforcement, fibers and matrix share the same silicone at different crosslink densities. The deformation mechanism relies on fiber extension and shortening. At 50\,\% nominal strain, specimens with aligned fibers carry 1.4 times the force of specimens with transverse fibers. In composites with stiff reinforcement, printed thermoplastic polyurethane fibers reinforce a soft silicone matrix. The deformation mechanism relies on matrix shear with limited fiber extension. At 20\,\% nominal strain, a change from aligned to oblique fibers reduces the force from 25 N to 5–6 N. Full-field measurements around geometric discontinuities reveal that fiber orientation can reduce global resistance but amplify local strain concentrations. We discover polyconvex anisotropic strain energy functions through data-adaptive splines and finite element model updating. Global force measurements alone fail to capture important differences in local deformation and constitutive behavior. A computational demonstrator illustrates how fiber orientation programs the contraction direction of a pre-stretched composite patch with nearly constant area reduction. Our findings establish two mechanistically distinct strategies to engineer soft fiber-reinforced composites with tailored anisotropy and mechanical functionality.
\end{abstract}


\section{Introduction}
\label{sec:introduction}
Fiber-reinforced polymer composites are commonly designed to resist deformation along the fibers. In soft composites, the purpose of reinforcement can be different. The material must often undergo large deformations while still providing support in selected directions. Fiber-guided actuators and soft robots use this combination to control motion \cite{Rus2015,Connolly2017,Roche2017}, while shape-morphing and mechanically programmable materials use it to direct changes in shape \cite{Gladman2016,Siefert2019,Ling2022}. Biological structures also combine deformability with directional reinforcement \cite{Yang2015,Mo2022}. In composite laminae attached to soft bodies, the resistance to deformation along the fibers can guide the motion of the body itself \cite{Kim2019}. Related requirements arise in surgical meshes and cardiac reinforcement \cite{Hernandez2011,Lubowiecka2015,Cordero2016,Fomovsky2012}, and in compliant interfaces and mechanically active dressings \cite{Wong2012,Mascharak2021,Gurtner2011,Li2017,Chansoria2024,Blacklow2019,Theocharidis2022,Yao2022}. In each case, the material must support a load in a preferred direction without being too stiff for its intended motion.

How soft can a fiber-reinforced composite remain while still providing directional support? The answer depends on how the fibers take part in the deformation. If the fibers are soft, they can deform together with the surrounding matrix. A composite can then remain soft even when extended along the fibers. It can also accommodate shortening in the fiber direction when loaded transversely, provided that the fibers remain integrated with the matrix. If the fibers are stiffer, the composite can still be soft, but only in deformation modes that engage the resistance of the fibers less strongly. An oblique tensile load, for example, need not produce as much fiber extension as a load parallel to the fibers. In this case, softness depends more strongly on the direction and nature of the imposed deformation. The two routes differ in whether the reinforcement itself can easily deform or whether the motion must limit its extension.

We investigate these routes using two planar elastomeric composites. In the first, the fibers and matrix are made from the same silicone at different mixing ratios, which change the crosslink density. We refer to this design strategy as \textit{compliant reinforcement} and to the resulting single-material architecture as \textit{auto-reinforced}. Its fibers are stiffer than the matrix but are themselves soft. In the second, printed thermoplastic polyurethane (TPU) fibers are embedded in a silicone matrix. We refer to this design strategy as \textit{stiff reinforcement} and to the resulting multi-material architecture as \textit{xeno-reinforced}. Its fibers resist extension more strongly and buckle under compression. The fibers are prepared before the matrix is cast in both systems, so their orientation can be set independently of the specimen outline. We compare the force required to extend specimens at a prescribed clamp displacement. Throughout this work, softness refers to low force at the same extension for the specified specimen geometry, rather than a universal modulus or a measure of how much deformation is recoverable. Directional support refers to the preferential resistance to deformation associated with the reinforcement.

A second question concerns where this support acts within a planar composite. The direction of reinforcement determines which material lines are harder to extend, but the deformation of those lines also depends on the specimen geometry. Holes and edge cut-outs interrupt fiber paths and create narrow ligaments in which extension, contraction and shear vary over short distances. Such geometric control of deformation is also used in mechanical metamaterials \cite{Bertoldi2017}. A force measured at the grip combines the response of all these regions. It cannot show where the fibers restrict deformation or where the surrounding material accommodates it. We therefore test two specimen geometries: rectangular specimens without holes (unperforated specimens) and specimens containing a circular hole and two opposing edge cut-outs (perforated specimens). The perforated specimens allow us to examine how that resistance is redistributed in a heterogeneous deformation.

Digital image correlation (DIC) provides the displacements and strains needed to examine this spatial response \cite{Sutton2009,Pan2009,Hild2006,Blaber2015}. Displacement fields show how the material moves between the grips. The principal strains reveal where extension concentrates and how the main directions of stretch change around an opening. Shear and changes in the shape of the material surrounding the opening provide complementary measures. These are kinematic observations, rather than direct measurements of stress in the fibers. To quantify the resistance to different deformation modes, we need a constitutive description that relates the observed deformation to the measured forces. Finite-element model updating (FEMU) provides this link by solving the experimental boundary-value problem and comparing the resulting forces and fields with the measurements \cite{Grediac2006,Avril2008,Lecompte2007,Bourdyot2026}.

Finite-strain hyperelasticity describes the resistance of a reinforced material through a strain energy that depends on the deformation and the reference fiber direction \cite{Holzapfel2000,Schroeder2008,Ehret2007}. Conventional energies prescribe the form of this dependence. Data-driven constitutive models instead learn it from observations \cite{Kirchdoerfer2016}, using, for example, neural networks \cite{Linka2021,Fuhg2022,Kalina2025,Thakolkaran2025}, Gaussian processes \cite{Frankel2020}, symbolic regression \cite{Abdusalamov2023}, neural ordinary differential equations \cite{Tac2026}, sparse identification \cite{Flaschel2022} or material fingerprinting \cite{Flaschel2026}. Here we use spline functions of deformation invariants \cite{Sussman2009,Dal2023,Tikenogullari2023}. This representation builds on our data-adaptive energies for isotropic elastomers \cite{Wiesheier2023,Wiesheier2024}, their extension to viscoelasticity \cite{Wiesheier2026V} and related work on biaxial deformation and fracture \cite{Moreno2025}. For one family of aligned fibers, transverse isotropy provides a natural symmetry for the effective material \cite{Klein2026,Riemer2026}. We select invariants that describe isotropic deformation and deformation associated with the fiber direction. One set of spline coefficients for each composite must describe all its tested orientations. By identifying the energies from forces alone and then from forces and fields together, we examine whether a law that describes the global resistance also describes where deformation takes place.

The goal of this work is thus to identify the mechanisms that allow fiber-reinforced composites to remain soft, to locate their directional effect within a planar specimen, and to quantify both aspects in an effective constitutive law. We first examine composites with compliant reinforcement and then composites with stiff reinforcement, using the same tensile geometry to compare their spatial deformation. Finally, a numerical example of a pre-stretched composite patch illustrates how the identified directionality can guide deformation in a different mechanical setting.

\section{Methods}
\label{sec:methods}
\subsection{Fabrication of composites with compliant and stiff reinforcement}
\label{sec:fabrication}
Composites with compliant reinforcement were manufactured from the two-component silicone ELASTOSIL P 7670 A/B (Wacker Chemie AG, Munich, Germany). The preformed fiber phase was mixed at an A:B ratio of 1:1 and the embedding matrix at 2:1. Fiber silicone was poured into two-part molds with matched semicircular grooves, vacuum-degassed for 5 min and cured at 90\,$^\circ$C for 60 min. The nominal fiber diameter was \qty{0.8}{\milli\meter}. Demolded fibers were arranged in locating frames at \qty{2}{\milli\meter} pitch (approximately 40 fibers per family). The uncured matrix was cast around the fiber frame, degassed for 5 min and cured at 90\,$^\circ$C for 60 min \cite{Moreno2024}. For stiff reinforcement, TPU harps were printed with aligned fibers and embedded in Ecoflex 00-30. We also manufactured composites with compliant reinforcement and two orthogonal fiber families using the same materials and fabrication route (Supplementary Note~1).

\subsection{Tensile tests and operational measure of softness}
\label{sec:tensile}
We tested rectangular specimens of dimensions $75\times65$ mm$^2$ and nominal thickness \qty{3}{\milli\meter}. We prepared two geometries: unperforated specimens and perforated specimens containing a central circular hole of \qty{13}{\milli\meter} diameter and two opposing edge cut-outs of \qty{32}{\milli\meter} diameter. In the perforated specimens, the narrowest ligaments were \qty{6}{\milli\meter} wide. Four Elastosil and three TPU/Ecoflex specimens were tested per architecture under displacement control at \qty{0.065}{\milli\meter\per\second}. Prescribed clamp displacements were \qty{32.5}{\milli\meter} and \qty{13}{\milli\meter}, respectively, corresponding to nominal strains of \qty{50}{\%} and \qty{20}{\%} relative to the \qty{65}{\milli\meter} reference dimension. Unperforated specimens with the same fiber orientations were also tested (Fig.~\ref{fig:platform}c). Tests affected by specimen slippage at the grips were excluded from the analysis. Only the loading branch of the tests on perforated specimens enters the calibration. Fiber angles are measured from the tensile ($Y$) axis. We compare the reaction force at the same clamp displacement for specimens of the same geometry; nominal strain is clamp displacement divided by \qty{65}{\milli\meter}. The aligned-to-transverse or aligned-to-oblique force ratio quantifies directional contrast, not an intrinsic stiffness ratio. The endpoints at \qty{50}{\%} and \qty{20}{\%} nominal strain are specific to their respective loading protocols.

\subsection{Full-field characterization of directional support}
\label{sec:dic}
The DIC suite MatchID provides in-plane displacement components $U_X,U_Y$ and Green–Lagrange strains $E_{XX}, E_{YY}, E_{XY}$ (tensorial shear) in reference coordinates. The subset is 21 pixels, the step is 10 pixels and the virtual strain window is $5\times5$. The image scales are approximately 0.072 and \qty{0.086}{\milli\meter} per pixel for Elastosil and TPU/Ecoflex, respectively. We analyze 104 images for Elastosil at $u_k=32.5k/103$ mm and 41 images for TPU/Ecoflex at $u_k=13k/40$ mm.

We convert the DIC coordinates from pixels to millimeters using the
specimen width and align the reference configurations at the center
of the circular hole. Replicate fields were combined at equal prescribed clamp displacement. We interpolate the fields onto a common \qty{2}{\milli\meter} grid, remove measurement artifacts and average each component. For visualization, native MatchID fields were registered and averaged on a finer \qty{0.42}{\milli\meter} visualization grid, with masked smoothing and boundary trimming. The comparison at approximately \qty{20}{\%} nominal strain requires valid measurements from at least two specimens of each composite at the same points. Calibration requires at least one valid measurement and a corresponding numerical value. 

The maximum in-plane principal strain $E_1$ is the largest eigenvalue of the in-plane Green–Lagrange tensor. Let $\Ftwo=\I_2+\nabla_{XY}\mathbf u$ denote the in-plane deformation gradient, where $\mathbf u$ is the in-plane displacement and $\I_2$ is the two-dimensional identity tensor. The unit reference eigenvector of the in-plane strain tensor $\mathbf N_1$ defines the direction of maximum in-plane stretch; the deformed direction is $\mathbf n_1=\Ftwo\mathbf N_1/|\Ftwo\mathbf N_1|$. We integrate this direction field to obtain the principal stretch lines. Furthermore, we characterize strain concentrations by the 95th percentile of $E_1$ and shear by the mean of $|E_{XY}|$. 

To quantify the deformation, we track a reference material ring of radius \qty{11}{\milli\meter} using the displacement field. If $\mu_1\geq\mu_2$ are the eigenvalues of the covariance matrix of the deformed ring coordinates, the apparent axis ratio is $\sqrt{\mu_1/\mu_2}$. Note that the ring is not the free hole boundary (Supplementary Note~4).

\subsection{Effective anisotropic strain energies}
\label{sec:energies}
We denote the three-dimensional deformation gradient by $\F=\I+\nabla_{\mathbf X} \mathbf{u}$, where $\I$ is the identity tensor and $\mathbf{u}$ is the displacement field. We define the right Cauchy–Green tensor as $\mathbf C=\F^{\mathrm{T}}\F$ and the cofactor as $\Hh=\operatorname{cof}\F$. Incompressibility ($J=\det\F=1$) is imposed by the plane-stress reduction in the tensile model and by a mixed pressure formulation in the host–patch model. 

Let $\avec$ denote the unit vector along the fibers in the reference configuration. We assume transverse isotropy with material symmetry group $D_\infty$, which includes rotations by arbitrary angles about the fiber axis and rotations that reverse its direction \cite{Riemer2026}. We select
\begin{align}
 I_1^{\mathrm{iso}} &= \F:\F, & I_2^{\mathrm{iso}} &= \Hh:\Hh,\\
 I_1^{\mathrm{ti}} &= |\F\avec|^2, & I_2^{\mathrm{ti}} &= |\Hh\avec|^2.
\end{align}
The notation $\mathcal I_\infty=\{I_1^{\mathrm{iso}}, I_2^{\mathrm{iso}}, I_1^{\mathrm{ti}}, I_2^{\mathrm{ti}}\}$ denotes the reduced set of scalar invariants selected for this symmetry group, not the group itself or a complete integrity basis. The subscript $\infty$ links the selected invariant set to $D_\infty$. The directional invariants measure the squared stretch along the fibers and the squared area ratio of material surfaces initially perpendicular to them. In particular, $\lambda_f=|\F\avec|=\sqrt{I_1^{\mathrm{ti}}}$ is the stretch of a reference material line along the reinforcement in the effective continuum. We evaluate it in the joint-fit tensile solutions and report the reference-area fraction with $\lambda_f<0.9999$ (Fig.~\ref{fig:energies}b). Other symmetry-admissible invariants were not included in the present reduced identification model \cite{Schroeder2008,Klein2026,Riemer2026}. The extension to the additional symmetry class is described in Supplementary Note~1.

The strain energy of each composite is
\begin{equation}
 \Psi(\F;\boldsymbol\eta)=\sum_{I_\alpha\in\mathcal I_\infty}\psi_\alpha(I_\alpha),\quad
 \psi_\alpha''(s)=\sum_{j=1}^{n_\alpha}\beta_{\alpha j}B_{\alpha j}(s),\quad
 \psi_\alpha'(s)=c_\alpha+\int_{s_{\alpha,-}}^s\psi_\alpha''(t)\,dt.
\end{equation}
Here $B_{\alpha j}$ are nonnegative B-spline basis functions for the curvature, $\beta_{\alpha j}\geq0$, and $c_\alpha\geq0$ is the slope at the left end of the calibrated invariant interval. We set $\psi_\alpha(I_\alpha(\I))=0$ for each strain energy contribution, so that the total strain energy vanishes in the undeformed configuration. We collect the slope and curvature coefficients in the parameter vector $\boldsymbol\eta$, with one block $[c_\alpha,\beta_{\alpha1},\ldots,\beta_{\alpha n_\alpha}]^T$ for each invariant. The spline constraints ensure that each strain energy contribution is convex and nondecreasing. Linear extrapolation with the respective boundary slopes preserves these properties outside the fitted invariant intervals. Since the invariants are convex functions of $\F$ or $\Hh$, the resulting strain energy is polyconvex \cite{Klein2026,Ball1976,Schroeder2005,Bonet2015}.

At the undeformed state $\F=\I$, pressure can absorb hydrostatic stress but not a deviatoric fiber stress. With the reference slopes defined as $h_\alpha=\psi'_\alpha(I_\alpha(\I))$,
the stress-free reference condition reduces to
\begin{equation}
 h_{I_1^{\mathrm{ti}}}-h_{I_2^{\mathrm{ti}}}=0,
\end{equation}
with the hydrostatic part removed by the pressure multiplier. On fixed spline domains, each reference slope is linear in $\boldsymbol\eta$, so the reference condition is a linear equality (Supplementary Note~5). We impose this equality separately from the nonnegative slope and curvature inequalities.

\subsection{Finite-element model updating}
\label{sec:femu}
Given the small thickness of the tensile specimens, we adopt a plane-stress formulation. Let $\Omega_0$ denote the reference midsurface and $d=\det\Ftwo>0$. Incompressibility determines the thickness stretch as $d^{-1}$, such that
$\F=\operatorname{diag}(\Ftwo,d^{-1})$. The vanishing stress in the thickness direction allows us to eliminate the pressure and express the strain energy solely in terms of the in-plane deformation gradient as
$\widehat\Psi(\Ftwo)=\Psi(\operatorname{diag}(\Ftwo,d^{-1}))$.
The weak form of equilibrium reads
\begin{equation}
 \int_{\Omega_0}
 t_0\frac{\partial\widehat\Psi}{\partial\Ftwo}:
 \nabla_{XY}\delta\mathbf u\,\mathrm{d}A=0
 \qquad\forall ~ \delta\mathbf u\in V_0,
\end{equation}
where $t_0$ is the reference thickness and $V_0$ is the space of admissible in-plane test functions vanishing on the grips. The remaining boundaries are traction-free. The common finite-element mesh is two-dimensional and contains 739 quadratic triangles and 1,575 nodes, with $t_0 = \qty{3}{\milli\meter}$ (Supplementary Fig.~5). We solve the nonlinear discrete equilibrium at successive loading increments and obtain reaction forces at the prescribed grip. The explicit reduced invariants are given in Supplementary Note~2. We implement the formulation in FEniCSx (v0.10.0) with PETSc, using the FEMExternalOperator interface to evaluate the spline-based constitutive functions and their derivatives.

At each selected loading step $k$ of orientation $e$, the finite-element state $\mathbf w_{ek}$ satisfies $\mathbf R_{ek}(\mathbf w_{ek},\boldsymbol\eta)=0$. We infer a single coefficient vector per material system in the main comparison by solving
\begin{equation}
\begin{aligned}
 \underset{\boldsymbol\eta,\{\mathbf w_{ek}\}}{\operatorname{minimize}}\quad &\omega_F\mathcal L_F+\omega_U\mathcal L_U+\omega_E\mathcal L_E,\\
 \text{subject to}\quad &\mathbf R_{ek}(\mathbf w_{ek},\boldsymbol\eta)=0\quad\forall(e,k),\\
 &\beta_{\alpha j}\geq0,\quad c_\alpha\geq0,\quad h_{I_1^{\mathrm{ti}}}-h_{I_2^{\mathrm{ti}}}=0.
\end{aligned}
\end{equation}

Here $\mathcal L_F,\mathcal L_U,\mathcal L_E$ are RMS-normalized mean squared residuals for reaction force, in-plane displacement and strain, respectively, averaged over orientations and loading steps. The force-only fit uses $[\omega_F,\omega_U,\omega_E]=[1,0,0]$ and the joint fit uses $[1,\frac12,\frac12]$, with equal component weights within each group. Eleven load steps per Elastosil orientation and ten per TPU/Ecoflex orientation enter each fit. For Elastosil the selected indices are $k=10,20,\ldots,100,103$; for TPU/Ecoflex they are $k=4,8,\ldots,40$, with $k=39$ replacing the last aligned frame. Supplementary Note~5 details the normalization and aggregation.

To compare numerical and measured strains, we reconstruct the numerical strains from a local bilinear fit of the finite-element displacement field sampled at the 25 points of the experimental $5\times5$ strain window (Supplementary Note~3).
For visualization, we evaluate the numerical strains directly from the local displacement gradients.

The invariant ranges sampled during heterogeneous deformation depend on the constitutive response and are not known a priori. We therefore adopt a block-alternating identification strategy, in which we optimize the spline coefficients on fixed domains and subsequently adapt the domains to the invariant ranges sampled by the finite-element solutions.

To identify the coefficient vector $\boldsymbol \eta$, we exploit the least-squares structure of the inverse problem through a constrained Gauss–Newton algorithm. Implicit differentiation of discrete equilibrium provides the residual sensitivities with respect to the material parameters. Each update minimizes a local quadratic approximation of the objective subject to the material constraints and a trust region. We retain the best feasible parameterization across domain updates. Details of the spline-domain adaptation, the constrained Gauss--Newton algorithm and the optimizer comparison are given in Supplementary Note~5 and Supplementary Table~4.

\subsection{Numerical host–patch example}
\label{sec:hostpatch}
The numerical demonstration uses the identified strain energies to model an equibiaxially pre-stretched patch ($\lambda_{\mathrm{p}}=1.3$) perfectly bonded over a circular opening in an initially relaxed neo-Hookean host. The host shear moduli are \qty{4.5}{\kilo\pascal} for Elastosil and \qty{72}{\kilo\pascal} for TPU/Ecoflex. The host is $100\times80\times2.5$ mm$^3$ with a $\sqrt{10}\,\unit{mm}$ radius opening; the bonded patch has radius $(\sqrt{10}+8)\,\unit{mm}$ and thickness \qty{1}{\milli\meter}. Its total deformation gradient is $\F_{\mathrm{patch}}=\F_{\mathrm{inc}}\operatorname{diag}(\lambda_{\mathrm{p}},\lambda_{\mathrm{p}},\lambda_{\mathrm{p}}^{-2})$. The outer faces of the host are clamped, and its bottom surface is supported by a Winkler foundation with a stiffness of \qty{0.015}{\newton\per\cubic\milli\meter} to prevent out-of-plane deformation \cite{Dillard2018}. We solve the three-dimensional release using mixed quadratic-displacement and linear-pressure finite elements. We quantify closure by the percentage reductions in the projected diameters along and perpendicular to the fibers and in the opening area at two depths (Supplementary Note~6).

\subsection{Statistical reporting}
\label{sec:stats}
Force-displacement curves show the retained replicate mean and one sample standard deviation. Field summaries use valid spatial observations. For a quantity $q$, the relative error is $\mathrm{NRMSE}_{\mathrm{RMS}}=\sqrt{\sum[\widehat q-q]^2/\sum q^2}$ and $R^2=1-\sum[\widehat q-q]^2/\sum[q-\overline q]^2$, summing over valid pairs from all fitted frames and orientations of the specified material system. We multiply the normalized error by 100 when reporting it as a percentage. Strain statistics use percentage points when reported in absolute units. No held-out validation, hypothesis test or independent host–patch experiment is claimed.

\section{Results}
\label{sec:results}
\subsection{Auto-reinforced composites remain soft because their fibers can deform}
\label{sec:res_self}
We first examine whether a composite can remain soft even when the imposed extension stretches its fibers. We mold fibers of Elastosil P 7670 at a mixing ratio of A:B = 1:1 and embed them in a softer matrix of the same elastomer at A:B = 2:1 (Fig.~\ref{fig:platform}a). The different mixing ratios result in different crosslink densities and thus different stiffnesses of the fibers and matrix \cite{Moreno2024}. We arrange the preformed fibers in 3D-printed locating frames before casting the matrix. The fibers remain well integrated with the matrix during loading, with no visible separation or buckling in the tested configurations. We can therefore examine four single-family orientations: 0\degc, +45\degc, \ensuremath{-}45\degc and 90\degc, measured from the tensile axis. Hereafter, we refer to these composites with compliant reinforcement as Elastosil. We test specimens with and without a circular hole and two opposing edge cut-outs (Fig.~\ref{fig:platform}b). We refer to these specimens as \textit{unperforated} and \textit{perforated}, respectively.

The unperforated specimens remain soft in all four orientations (Fig.~\ref{fig:platform}c). At \qty{32.5}{\milli\meter} clamp displacement, corresponding to \qty{50}{\%} nominal strain, the aligned specimens carry approximately \qty{5.1}{\newton} and the transverse specimens approximately \qty{3.6}{\newton}. The forces for specimens with oblique fibers lie between them. The 1.4-factor difference shows that the fibers provide directional support, although even the specimens loaded along the fibers remain highly extensible. The composite remains soft even when the fibers stretch, because the fibers themselves are soft.

The same mechanism also permits deformation modes in which the fibers shorten. When loaded across the reinforcement, the specimens extend in the tensile direction and contract laterally, so material lines parallel to the fibers can shorten. Unlike a stiff reinforcement that buckles when compressed, the soft silicone reinforcement remains visibly integrated with the surrounding matrix. The calibrated local stretch fields quantify this shortening below. This ability is particularly useful in heterogeneous deformation, where extension along one fiber segment can coexist with shortening elsewhere.

We next examine the perforated specimens (Fig.~\ref{fig:platform}b). These openings interrupt the reinforcement and reduce the material available to transfer load between the grips. At \qty{50}{\%} nominal strain, the perforated specimens carry \qty{3.04}{\newton} along the fibers and \qty{2.26}{\newton} across them (Fig.~\ref{fig:platform}d). The openings reduce the force in both orientations, but the aligned-to-transverse ratio remains close to that of the unperforated specimens (1.35 versus 1.4). The ability to undergo large extension at low force is therefore retained even when the geometry introduces a heterogeneous deformation. Adding a second orthogonal family also retains the low-force response and the ability to accommodate shortening (Supplementary Note~1 and Supplementary Fig.~1). Compliant reinforcement provides a first route to soft yet directional composites: the fibers are stiffer than the matrix and therefore provide directional support, but they can themselves undergo large changes in length.

\subsection{Xeno-reinforced composites remain soft when deformation does not engage fiber extension}
\label{sec:res_hetero}
\begin{figure}[!htbp]\centering\includegraphics[width=0.96\textwidth]{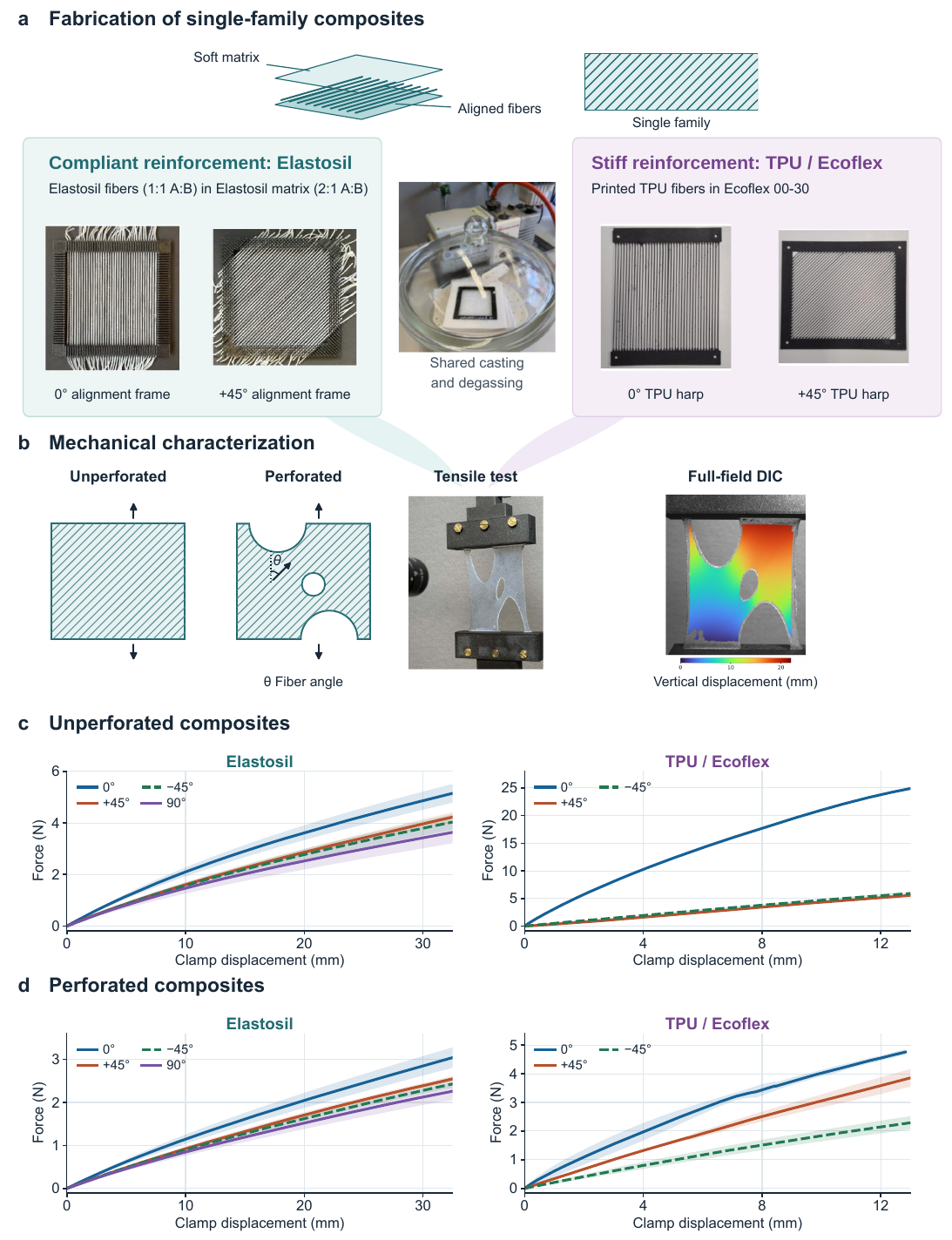}
\caption{\textbf{Two routes to softness in single-family polymer composites: experimental results.} \textbf{a}, Compliant reinforcement with Elastosil fibers in alignment frames and stiff reinforcement with TPU harps, with the casting and vacuum-degassing setup. \textbf{b}, Unperforated and perforated specimen schematics, tensile fixture and representative Elastosil DIC vertical-displacement field. \textbf{c,d}, Mean force–displacement curves for unperforated and perforated specimens, respectively. Shading indicates one sample standard deviation of retained repeats.}
\label{fig:platform}
\end{figure}

We next examine the second route, in which softness depends on how the imposed motion engages stiffer fibers. We print aligned TPU fiber harps and embed them in Ecoflex 00-30 (Smooth-On, Inc., Macungie, PA, USA; Fig.~\ref{fig:platform}a). The TPU fibers resist extension more strongly than the molded silicone fibers and buckle under compression. We test the composites with stiff reinforcement at 0\degc, +45\degc and \ensuremath{-}45\degc, and limit their nominal tensile strain to \qty{20}{\%} (\qty{13}{\milli\meter} clamp displacement) due to inelastic behavior at larger deformations. We refer to this system as TPU/Ecoflex.

In the unperforated specimens, changing the fiber orientation has a much larger effect on the tensile force than in Elastosil (Fig.~\ref{fig:platform}c). When the fibers are aligned with the tensile axis, the force reaches approximately \qty{25}{\newton} at \qty{20}{\%} nominal strain. With the fibers oriented at either +45\degc or \ensuremath{-}45\degc, the force reaches only \qtyrange{5}{6}{\newton} at the same strain. The specimens with oblique fibers thus undergo the same prescribed extension with roughly one-quarter to one-fifth of the force of the aligned specimens. In aligned loading, extension directly stretches the reinforcement. In a homogeneous in-plane stretch without shear, the fiber stretch satisfies $\lambda_f^2=\lambda_Y^2\cos^2\theta+\lambda_X^2\sin^2\theta$, where $\lambda_Y$ and $\lambda_X$ are the axial and transverse stretches. When $\lambda_X<\lambda_Y$, oblique fibers stretch less than fibers aligned with the tensile axis. The composite can therefore remain soft even when its fibers are stiff.

The role of the fiber paths becomes more evident when the specimens contain holes (Fig.~\ref{fig:platform}d). At a common clamp displacement of \qty{12.62}{\milli\meter}, the force decreases from \qty{4.71}{\newton} at 0\degc to \qty{2.23}{\newton} at \ensuremath{-}45\degc, with the +45\degc response between them. The aligned-to-oblique contrast is now about 2.1, rather than four to five in the specimens without openings near \qty{13}{\milli\meter} clamp displacement. For Elastosil, the corresponding change in orientation at \qty{12.62}{\milli\meter} reduces the force from 1.40 to \qty{1.10}{\newton}. Hence the same openings have a much greater effect on the directional force contrast in the composites with stiff reinforcement than in those with compliant reinforcement. This is consistent with the interruption of fiber paths having a larger effect when those paths resist extension strongly.

\begin{figure}[!htbp]
\centering
\includegraphics[width=0.99\textwidth]{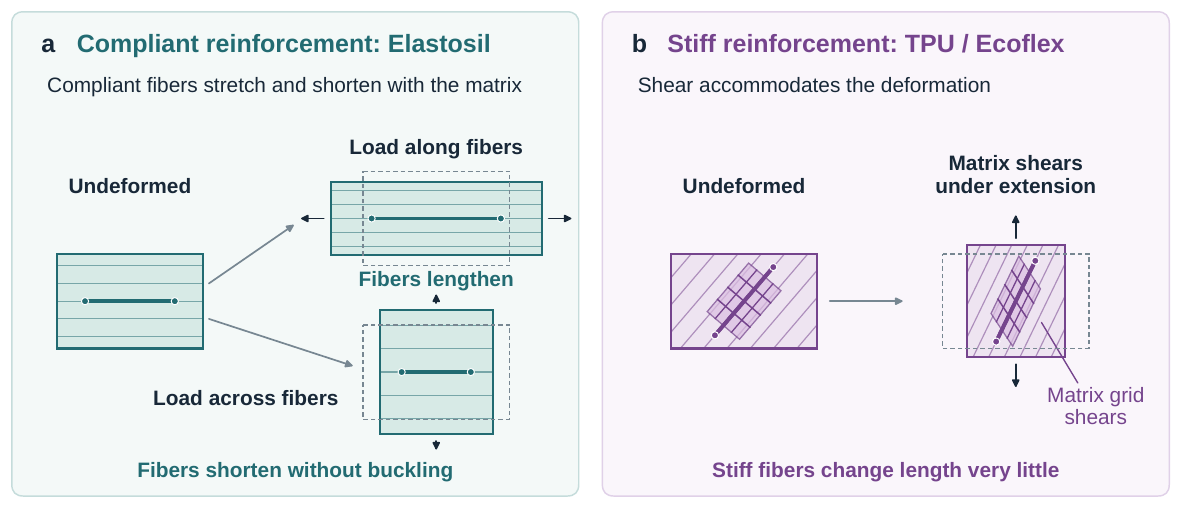}
\caption{\textbf{Two mechanisms of softness in fiber-reinforced composites.}
\textbf{a}, In composites with compliant reinforcement, the soft fibers accommodate
extension and shortening without visible buckling.
\textbf{b}, In composites with stiff reinforcement, softness arises from
deformation modes that engage shear along the fibers while
involving little fiber extension.}
\label{fig:mechanisms}
\end{figure}

The force–displacement responses of the two oblique TPU/Ecoflex orientations (+45\degc, \ensuremath{-}45\degc) are nearly identical in specimens without openings but differ in specimens with openings. The opposing edge cut-outs break reflection symmetry about the loading axis, so changing the sign of the fiber angle changes how the reinforcement passes through the ligaments. The global resistance to extension then depends not only on the angle between the fibers and the tensile axis, but also on the paths available to the reinforcement. The tensile force therefore depends on both fiber orientation and specimen geometry. Figure~\ref{fig:mechanisms} illustrates the two mechanisms of softness, and Table~\ref{tab:strategies} summarizes the two design strategies: compliant reinforcement provides fiber-stretch-mediated softness, and stiff reinforcement provides matrix-shear-mediated softness. We next examine how these differences are reflected in the local deformation.

\begin{table}[!htbp]
\centering
\footnotesize
\caption{\textbf{Two design strategies for soft fiber-reinforced composites.} Compliant and stiff reinforcement differ in material architecture and mechanism of softness.}
\label{tab:strategies}
\begin{tabularx}{\textwidth}{@{}>{\raggedright\arraybackslash}p{0.21\textwidth}>{\raggedright\arraybackslash}X>{\raggedright\arraybackslash}X@{}}
\toprule
\textbf{Design strategy} & \textbf{Compliant reinforcement} & \textbf{Stiff reinforcement}\\
\midrule
Material architecture & Single-material composite (auto-reinforced) & Multi-material composite (xeno-reinforced)\\
\addlinespace
Fibers and matrix & Elastosil fibers in an Elastosil matrix of lower crosslink density & TPU fibers in an Ecoflex matrix\\
\addlinespace
Mechanism of deformation & Fiber-dominated deformation & Shear-dominated deformation\\
\addlinespace
Mechanism of softness & Fiber-stretch-mediated softness & Matrix-shear-mediated softness\\
\addlinespace
Suited to & Softness in many deformation modes & Strong resistance in selected deformation modes\\
\bottomrule
\end{tabularx}
\end{table}

\subsection{Fiber orientation determines where the composite deforms}
\label{sec:res_fields}
\begin{figure}[!htbp]\centering\includegraphics[width=0.99\textwidth]{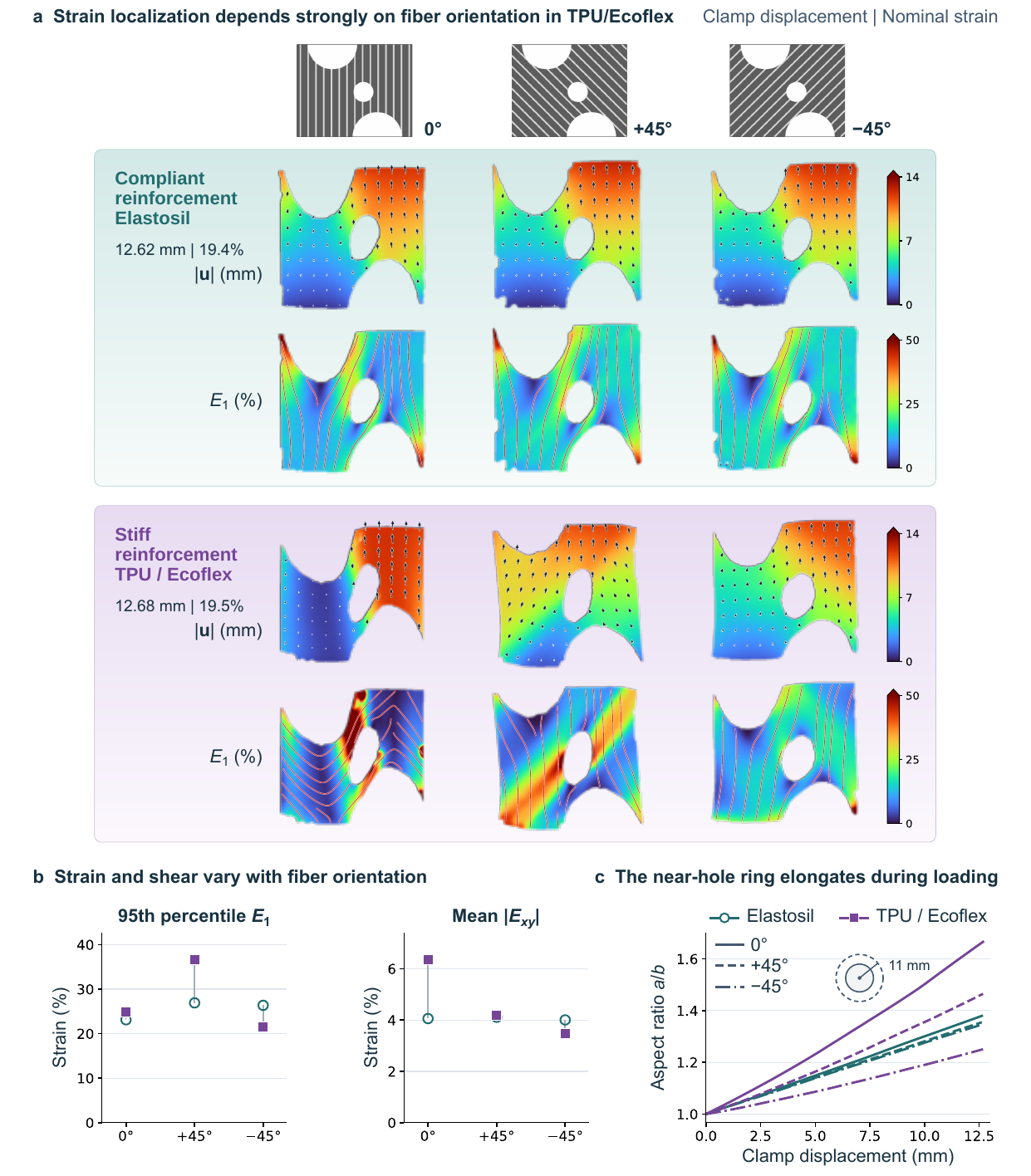}
\caption{\textbf{Spatial signatures of directional support at comparable nominal strain: experimental results.} \textbf{a}, Displacement magnitude $|\mathbf u|$ and maximum in-plane principal Green–Lagrange strain $E_1$ on the mean deformed shapes at \qty{12.62}{\milli\meter} (Elastosil) and \qty{12.68}{\milli\meter} (TPU/Ecoflex). Arrows indicate the direction and relative magnitude of displacement, while the principal stretch lines follow the local directions of maximum stretch in the deformed configuration. Insets show the fiber orientations. Contours use lightly smoothed averaged DIC fields with at least two contributors. \textbf{b}, 95th percentile of $E_1$ and mean absolute shear strain on common support. \textbf{c}, Apparent axis ratio of a material ring surrounding the central hole, with an initial radius of \qty{11}{\milli\meter}. The strain fields depend more strongly on fiber orientation in TPU/Ecoflex than in Elastosil.}
\label{fig:fields}
\end{figure}

To analyze how the fiber orientation affects deformation, we compare the measured fields in the perforated composites at similar nominal strain: \qty{19.4}{\%} in Elastosil (\qty{12.62}{\milli\meter}) and \qty{19.5}{\%} in TPU/Ecoflex (\qty{12.68}{\milli\meter}). We use the three orientations common to both systems (Fig.~\ref{fig:fields}a). The displacement magnitude and vectors show how the imposed motion is distributed over the specimen. The maximum principal Green–Lagrange strain $E_1$ and the principal stretch lines indicate where and in which directions the material stretches most. Together, they describe the spatial effect of directional support, without interpreting strain trajectories as force paths.

In the composites with compliant reinforcement, the displacement changes gradually between the grips. The ligaments between the central hole and the edge cut-outs accommodate transverse contraction and shear, and the principal-strain lines bend around the openings. The displacement and strain patterns remain similar at 0\degc, +45\degc and \ensuremath{-}45\degc. They are similar across fiber
orientations even at \qty{50}{\%} nominal strain (Supplementary Figs.~2 and 4). The fibers provide measurable directional resistance in the global force, but the soft reinforcement can deform with the matrix, so changing its orientation produces relatively small changes in where the composite extends.

In the composites with stiff reinforcement, changing the fiber orientation changes where extension takes place. For aligned fibers, a sharp displacement transition near the hole separates regions of low and high displacement. The maximum principal strain is almost zero in a band to the left of the hole, while extension and shear concentrate in the adjacent ligament. With oblique fibers, the displacement transition becomes diagonal or more diffuse. In one oblique orientation, a band of large principal strain passes through the specimen; in the other, extension is distributed more broadly. The principal-strain lines change accordingly. Thus a smaller global tensile force can coexist with strong local directionality: the material can deform more easily overall because deformation is accommodated in different regions, not because reinforcement has ceased to affect it.

We quantify the magnitude of these changes using the 95th percentile of $E_1$ and the mean absolute tensorial shear strain $|E_{XY}|$ (Fig.~\ref{fig:fields}b). At 0\degc, the principal-strain percentile increases from \qty{23.1}{\%} in Elastosil to \qty{24.9}{\%} in TPU/Ecoflex, and the mean absolute shear strain increases from 4.1 to \qty{6.4}{\%}. At +45\degc, the principal-strain percentile increases from 26.9 to \qty{36.7}{\%}, whereas at \ensuremath{-}45\degc it decreases from 26.4 to \qty{21.6}{\%}. For stiff reinforcement, the specimen with the largest force is therefore not the specimen with the highest principal-strain percentile. Changing the fiber orientation can reduce the tensile force while increasing local strain.

The displacement of material near the central hole provides a further measure of directional support (Fig.~\ref{fig:fields}c). We track a reference material ring of radius \qty{11}{\milli\meter} surrounding the hole, rather than its free boundary. At approximately \qty{20}{\%} nominal strain, the apparent axis ratio of this ring is 1.35–1.38 across the three Elastosil orientations. For TPU/Ecoflex, it ranges from 1.25 at \ensuremath{-}45\degc to 1.67 at 0\degc, with +45\degc reaching 1.46. The fiber orientation therefore influences both where material extends and the shape change of a region around the opening. The global directional force contrast is weakened by the openings in TPU/Ecoflex, but the spatial response remains strongly orientation-dependent. A characterization of soft directional composites must account for both the force required to deform them and the deformation fields that accompany that force.

\subsection{Anisotropic strain energies quantify softness and directional support}
\label{sec:res_energies}
\begin{figure}[!htbp]\centering\includegraphics[width=0.88\textwidth]{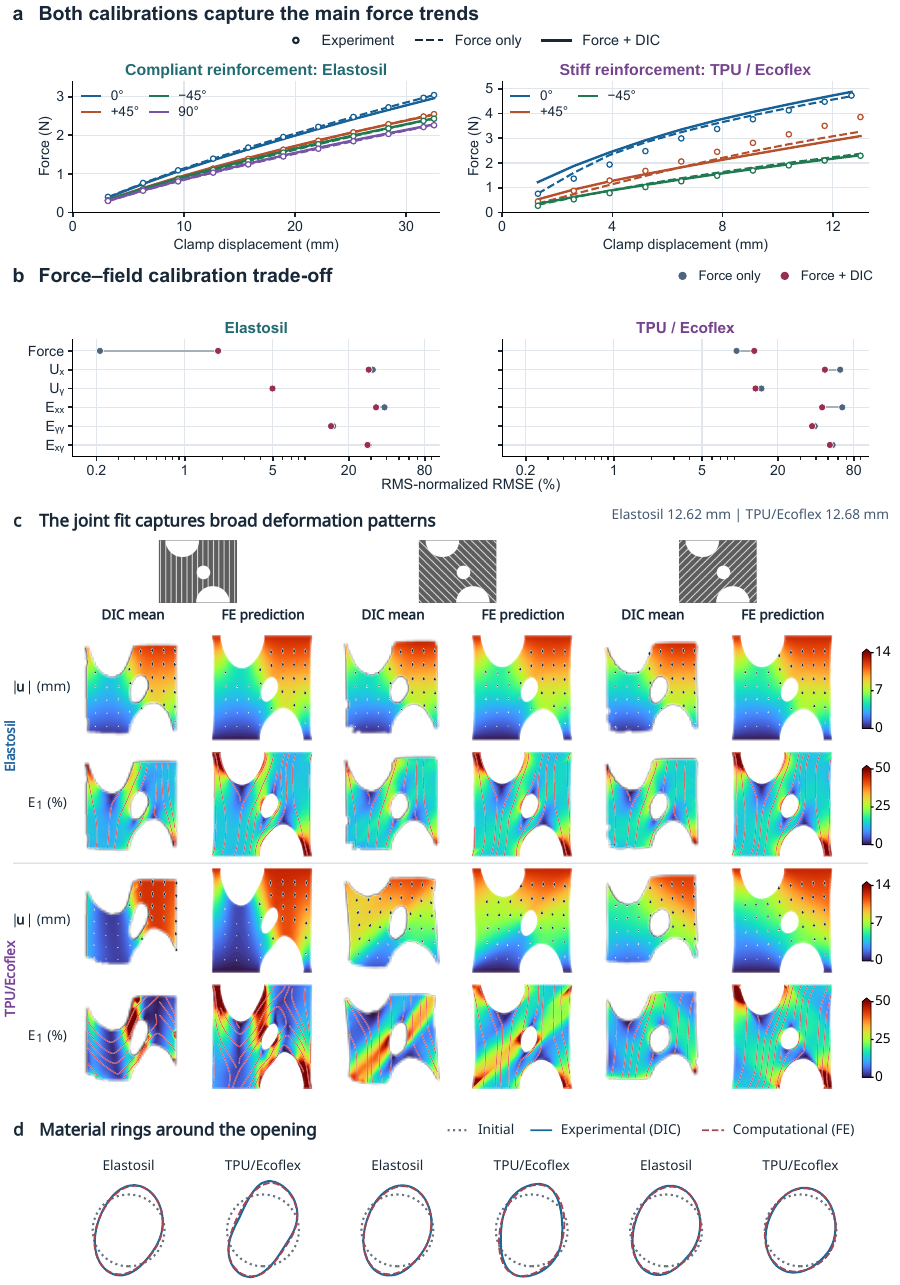}
\caption{\textbf{Computational quantification of global and local deformation using anisotropic strain energies.} \textbf{a}, Measured reaction forces at calibration states and predictions of the two fits. \textbf{b}, RMS-normalized errors on a logarithmic scale. \textbf{c}, Measured and predicted displacement magnitude and maximum in-plane principal strain on deformed shapes at \qty{12.62}{\milli\meter} for Elastosil and \qty{12.68}{\milli\meter} for TPU/Ecoflex. Arrows indicate the direction and relative magnitude of displacement, while the principal stretch lines follow the local directions of maximum stretch in the deformed configuration. FE fields use the joint fit; reported strain errors use observations evaluated over the DIC strain window. \textbf{d}, Measured and predicted contours of the deformed material ring, translated to a common center. Dotted circles indicate the undeformed ring with a radius of \qty{11}{\milli\meter}.}
\label{fig:calibration}
\end{figure}

The force-displacement curves quantify how soft the tested specimens are, and the full fields show where they deform. To relate these observations to the resistance of the material under other deformation modes, we identify one effective transversely isotropic strain energy for each single-family composite. The strain energy is a sum of data-adaptive spline functions of selected isotropic and directional invariants (\cref{sec:energies}). All orientations of a given material share the same spline coefficients; only the reference fiber orientation changes. The model describes the effective composite rather than the individual fiber and matrix phases. We solve the tensile problems for perforated specimens using an incompressible plane-stress reduction and compare identification from force alone with identification from forces, displacements and Green–Lagrange strains jointly (Fig.~\ref{fig:calibration}a,b).

The force-only fits reproduce the Elastosil loading curves closely but leave discrepancies in local deformation. Including the DIC observations reduces the RMS-normalized error of $E_{XX}$ from 38.4 to \qty{32.9}{\%} in Elastosil and from 64.7 to \qty{44.8}{\%} in TPU/Ecoflex. The corresponding force errors increase from 0.2 to \qty{1.8}{\%} and from 9.4 to \qty{13.0}{\%}, respectively; the pooled force $R^2$ values of the joint fits are 0.998 and 0.931 (Supplementary Table~1). The trade-off reflects the different information supplied by reaction forces and field observations. An accurate force prediction does not guarantee an accurate prediction of the local deformation.

The identified constitutive laws reproduce the gradual displacement transition and ligament strain concentrations in Elastosil at approximately \qty{20}{\%} nominal strain (Fig.~\ref{fig:calibration}c) and at \qty{50}{\%} nominal strain (Supplementary Fig.~4). For TPU/Ecoflex, the model qualitatively captures the steep displacement transition in the 0\degc specimen, the concentrated deformation in the adjacent ligament and the broad differences between the specimens with oblique fibers. The principal-strain trajectories convincingly match the experimental patterns, although differences remain in the positions and intensities of strain localization. In the loading-aligned TPU/Ecoflex specimen, the joint model gives an orientation-resolved $R^2$ of \ensuremath{-}0.46 for axial strain $E_{YY}$. It also underestimates the elongation of the material ring around the hole, although it captures the ordering of axis ratios across orientations. The largest discrepancy occurs in the aligned TPU/Ecoflex specimen, with an axis ratio of 1.57 predicted and 1.67 measured (Fig.~\ref{fig:calibration}d).

The improvement is strongest for TPU/Ecoflex specimens with oblique fibers, where including DIC raises $R^2$ for $E_{XX}$ from 0.29 to 0.73 at +45\degc and from \ensuremath{-}0.08 to 0.72 at \ensuremath{-}45\degc (Supplementary Table~2). The axial reaction force constrains transverse deformation only indirectly. The aligned TPU/Ecoflex specimen is difficult to describe: its transverse-displacement $R^2$ changes from \ensuremath{-}1.17 to \ensuremath{-}1.02.

\begin{figure}[!htbp]\centering\includegraphics[width=0.98\textwidth]{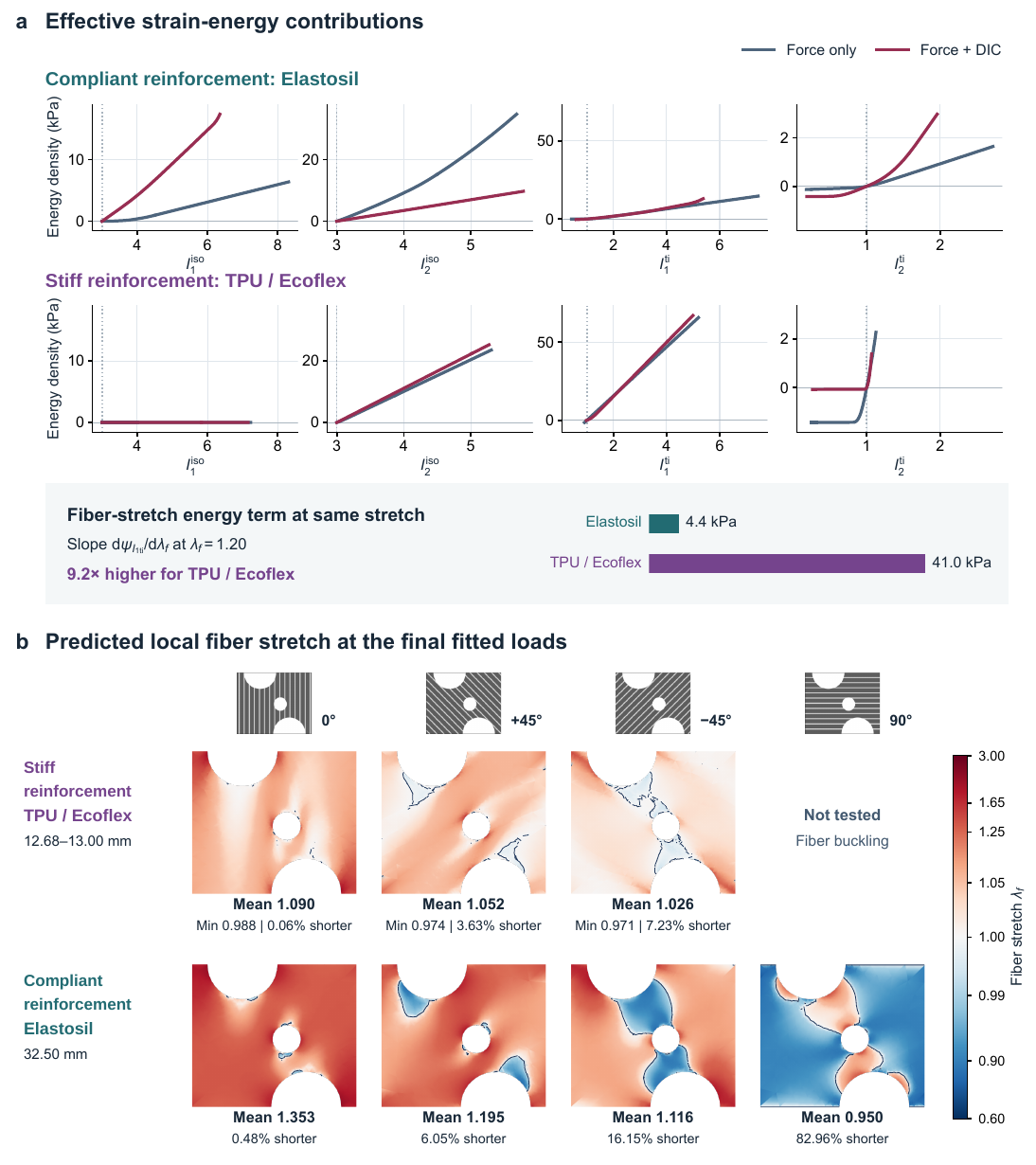}
\caption{\textbf{Constitutive signatures of the two mechanisms of softness: computational results.} \textbf{a}, Strain energy functions for the force-only and joint force–DIC fits. \textbf{b}, Joint-fit predictions of the stretch $\lambda_f=|\F\avec|$ of material lines along the reinforcement in the reference configuration at the final calibration steps (\qty{12.675}{\milli\meter} for aligned TPU/Ecoflex, \qty{13}{\milli\meter} for oblique TPU/Ecoflex and \qty{32.5}{\milli\meter} for Elastosil). Blue outlines mark $\lambda_f<0.9999$; the percentages are the corresponding reference-area fractions and $\lambda_{\min}$ refers to the minima in the plotted TPU/Ecoflex fields. The 90\degc TPU/Ecoflex specimen was not tested.}
\label{fig:energies}
\end{figure}

The fitted strain energy functions quantify the difference between the two routes to softness (Fig.~\ref{fig:energies}a). In Elastosil, including DIC changes the relative contributions of the isotropic invariants substantially while leaving the force curve almost unchanged. At $I_1^{\mathrm{iso}}=4$, the strain energy contribution increases from 0.39 to \qty{4.19}{\kilo\pascal} whereas at $I_2^{\mathrm{iso}}=4$, it decreases from 9.19 to \qty{3.49}{\kilo\pascal}. Similar global force responses can therefore arise from distinct decompositions of the effective strain energy. In the TPU/Ecoflex constitutive law, the fiber-stretch contribution rises much more steeply than in Elastosil: at $I_1^{\mathrm{ti}}=4$, the fitted functions give 49.9 and \qty{7.0}{\kilo\pascal}, respectively. The strain energy contribution associated with area changes perpendicular to the fibers is also larger in TPU/Ecoflex. These are comparisons of strain energy functions at equal invariant arguments, not strain energy partitions of an actual deformation. The invariants are kinematically coupled, and their contributions are effective material terms rather than separately identified constituent energies. Their reference-shifted directional terms may individually become negative; the total strain energy remains nonnegative under the stated constraints (Supplementary Note~5).

The identified energies also allow us to calculate the local stretch along the fibers (Fig.~\ref{fig:energies}b). At \qty{50}{\%} nominal strain, the material lines parallel to the fibers shorten over approximately \qty{83}{\%} of the reference area of the Elastosil specimen with transverse fibers. For TPU/Ecoflex, the mean predicted fiber stretch decreases from 1.090 at 0\degc to 1.052 at \ensuremath{+}45\degc and 1.026 at \ensuremath{-}45\degc. Thus, the lower tensile forces of specimens with oblique fibers are accompanied by smaller fiber stretches. These stretches describe material lines in the effective continuum rather than individual fibers.

The corresponding identification for two orthogonal fiber families is presented in Supplementary Note~1 and Supplementary Fig.~3.

\subsection{A numerical demonstrator: directional contraction at fixed pre-stretch}
\label{sec:res_patch}
\begin{figure}[!htbp]\centering\includegraphics[width=0.97\textwidth]{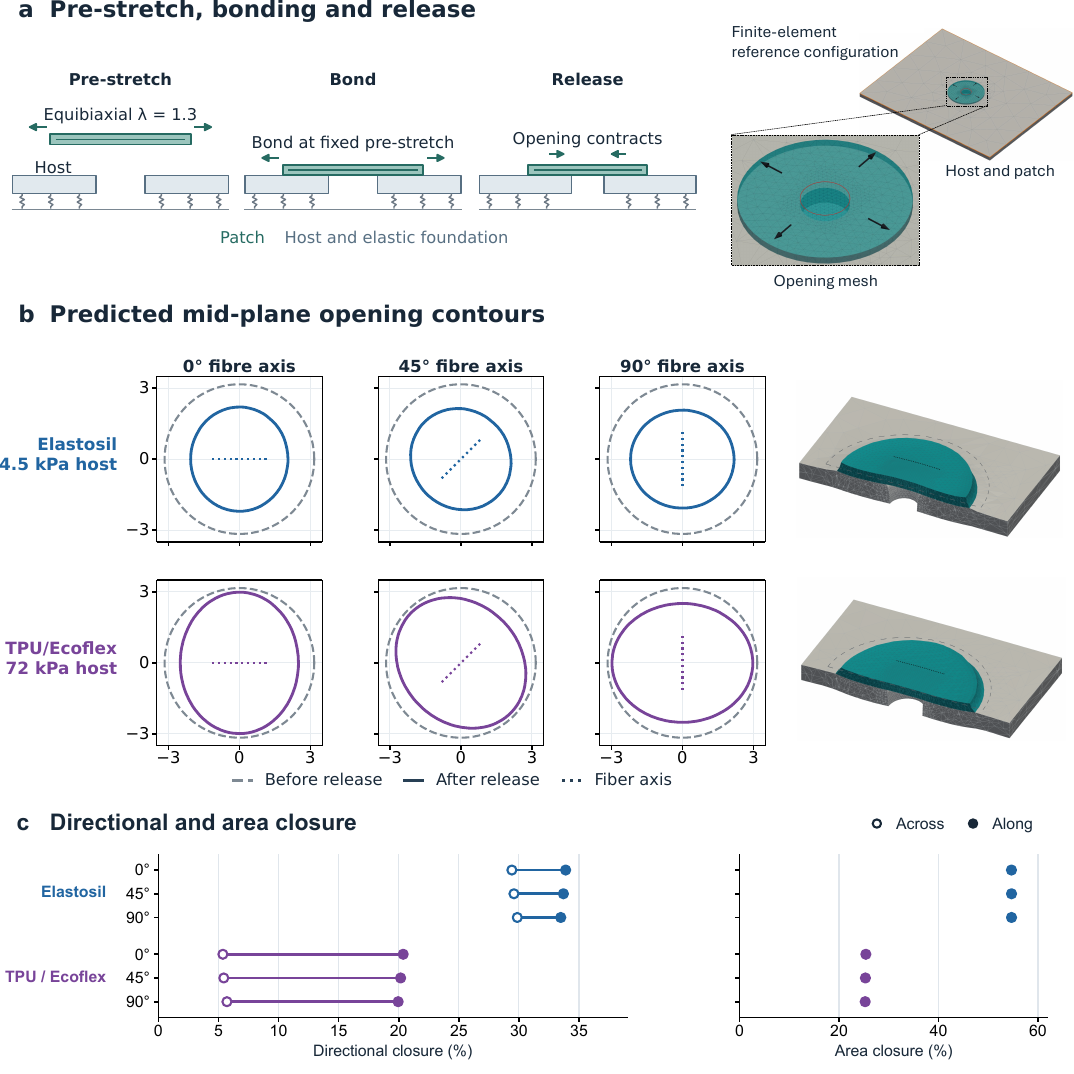}
\caption{\textbf{Numerical demonstration of directional contraction at fixed equibiaxial pre-stretch.} \textbf{a}, Pre-stretch, bonding and release, and the three-dimensional finite-element reference configuration. \textbf{b}, Predicted host mid-plane opening contours before and after release for fiber orientations of 0\degc, 45\degc and 90\degc from global $x$. Coordinates are in millimeters. The renderings show sectioned, cropped views of the released 0\degc patch and host. \textbf{c}, Percentage reduction of projected diameter across and along the fiber direction, and area reduction at the host mid-plane. Host shear modulus and pre-stretch are fixed within each series but host modulus differs between series. Values in c are replotted from Supplementary Table~3; crossed-family cases are reported in the supplement.}
\label{fig:patch}
\end{figure}

We finally illustrate how the anisotropic behavior of the composites can direct contraction in a different mechanical setting. We use the identified strain energies to model a circular composite patch, pre-stretched equibiaxially to $\lambda_{\mathrm{p}}=1.3$, bonded over an opening in an initially relaxed, compliant host and released (Fig.~\ref{fig:patch}a). For each material series, we hold the pre-stretch and host properties fixed and vary only the reference fiber orientation (0\degc, 45\degc and 90\degc from the global $x$ axis).

The patch with compliant reinforcement produces a nearly circular opening after release (Fig.~\ref{fig:patch}b). At 0\degc, the projected opening diameter at the host mid-plane decreases by \qty{33.9}{\%} along the fibers and \qty{29.4}{\%} across them. In the series with stiff reinforcement, the corresponding values are \qty{20.4}{\%} and \qty{5.4}{\%}. The more pronounced directional difference in this configuration is accompanied by a more elliptical opening. Changing the fiber orientation changes the direction of preferential contraction. Across orientations, the predicted difference between closure along and across the fibers is 3.6–4.5 percentage points for Elastosil and 14.2–15.0 points for TPU/Ecoflex (Fig.~\ref{fig:patch}c). The area reduction remains almost constant within each series (\qty{54.7}{\%} and \qtyrange{25.3}{25.4}{\percent}, respectively). Thus the directional support can change where the host contracts at fixed pre-stretch, with little change in the reduction of opening area.

Additional simulations with two orthogonal fiber families and closure measures at two depths are given in Supplementary Note~6 and Supplementary Table~3. The release of the pre-stretched patches is visualized in Supplementary Movies~1--3.

\section{Discussion}
\label{sec:discussion}
We fabricate, test and model two composites that illustrate different mechanisms of softness. In composites with compliant reinforcement, fibers and matrix are made from the same material at different crosslink densities. The soft fibers accommodate extension and shortening without visible buckling. The composite remains highly extensible even when the tensile load is aligned with the reinforcement. Its moderate directional force contrast is part of the answer to how a composite can remain soft while providing support along a preferred direction. In stiff reinforcement, the fibers resist extension more strongly. The composite can still undergo low-force deformation, but its softness depends strongly on how the imposed motion engages the fibers. This distinction is evident in the large change in tensile force between TPU/Ecoflex specimens with aligned and oblique fibers. Neither route is inherently preferable: the choice depends on whether the composite must remain soft in many deformation modes or provide strong resistance in selected modes.

The comparison of perforated and unperforated specimens reveals the spatial nature of the second mechanism. The die-cut holes and edge cut-outs reduce the directional force contrast more strongly in TPU/Ecoflex than in Elastosil, consistent with the importance of continuous reinforcement paths in the stiffer-fiber system. Yet the principal strain fields and near-hole shape changes remain strongly dependent on the fiber orientation. A low force therefore does not establish that the local support is weak or uniform. Full-field kinematics reveal where extension is concentrated and where it is restricted, while a constitutive law is needed to relate those patterns to resistance. The measured fields do not directly resolve the loads in individual fibers, nor do principal-strain lines describe stress trajectories.

The identified energies quantify these differences in an effective material description. The much steeper fiber-stretch contribution of TPU/Ecoflex is consistent with the need to limit costly fiber extension to retain softness. The lower directional strain energy scale of Elastosil is consistent with softness even along the fibers. The identification also demonstrates why force measurements alone are insufficient: nearly indistinguishable global responses can correspond to different strain energy functions and local deformations. Including field observations improves several of the predicted strain components at the expense of some force accuracy. However, these improvements do not establish the uniqueness of the effective strain energy or independent predictive validity. The strain energy contributions are coupled through the deformation and capture the continuum behavior of the composites.

The mechanisms examined here apply to the tested material systems and loading modes. Both the fiber and matrix change between the two systems; isolating the role of fiber stiffness would require matched matrices, constituent tests and controlled fiber fractions. In particular, the lower force of the oblique TPU/Ecoflex specimens is consistent with less costly fiber extension, but the present fields do not directly measure the extension of individual fibers. The stretch in the direction of the fibers, obtained from the
measured strain fields, would provide a more direct test of this
interpretation. The observed inelasticity of TPU/Ecoflex at larger deformations also means that softness in loading does not necessarily translate into recoverable elasticity. Cyclic and multiaxial tests would help separate dissipative effects and constrain the constitutive response under deformation paths not sampled here.

Finally, the numerical demonstrator illustrates how the anisotropic behavior of the composites can direct contraction at a fixed equibiaxial pre-stretch. The host stiffness differs between the two series, and patch release is predicted using constitutive laws identified from loading data. Quantitative verification requires independent release experiments and a comparison at the same host stiffness.

Taken together, the results identify two routes to soft directional composites: fibers that can deform readily and deformation modes that limit the extension of stiffer fibers. The geometry and fiber orientation determine how these mechanisms are expressed locally. Combining force measurements with full-field deformation and an effective anisotropic strain energy makes it possible to distinguish their mechanical consequences.

\section*{Data availability}
The experimental force–displacement data and digital image correlation fields, the calibrated strain energy parameters and the simulation results supporting the findings of this study are available at \url{https://doi.org/10.5281/zenodo.24929829}.


\section*{Funding}
M.A.M.-M. acknowledges support from the FAU Competence Center Engineering of Advanced Materials (FAU EAM) through an EAM Starting Grant. S.W., P.S. and M.A.M.-M. acknowledge support from the European Research Council (ERC) under the Horizon Europe programme (grant no. 101052785, project SoftFrac). E.K. acknowledges support from the European Research Council (ERC) under the Horizon Europe programme (grant no. 101141626, project DISCOVER). Funded by the European Union. Views and opinions expressed are however those of the author(s) only and do not necessarily reflect those of the European Union or the European Research Council Executive Agency. Neither the European Union nor the granting authority can be held responsible for them.
\begin{figure}[H]
\includegraphics[width=0.3\textwidth]{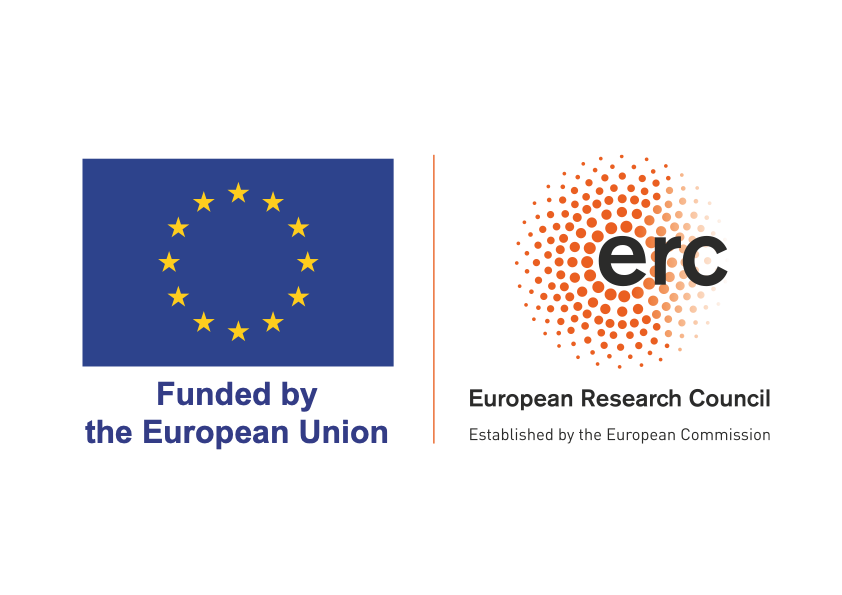}
\end{figure}

\section*{Author contributions}
M.A.M.-M. conceptualized and supervised the study. S.W. and M.A.M.-M. performed the experiments. S.W. and M.A.M.-M. developed the computational framework. S.W., E.K., P.S. and M.A.M.-M. performed the formal analysis. P.S. and M.A.M.-M. acquired funding. S.W. and M.A.M.-M. wrote the manuscript. All authors reviewed and approved the submitted version.

\section*{Competing interests}
The authors declare no competing interests.

\bibliographystyle{elsarticle-harv}

\begin{thebibliography}{61}
\expandafter\ifx\csname natexlab\endcsname\relax\def\natexlab#1{#1}\fi
\providecommand{\url}[1]{\texttt{#1}}
\providecommand{\href}[2]{#2}
\providecommand{\path}[1]{#1}
\providecommand{\DOIprefix}{doi:}
\providecommand{\ArXivprefix}{arXiv:}
\providecommand{\URLprefix}{URL: }
\providecommand{\Pubmedprefix}{pmid:}
\providecommand{\doi}[1]{\href{http://dx.doi.org/#1}{\path{#1}}}
\providecommand{\Pubmed}[1]{\href{pmid:#1}{\path{#1}}}
\providecommand{\bibinfo}[2]{#2}
\ifx\xfnm\relax \def\xfnm[#1]{\unskip,\space#1}\fi
\bibitem[{Abdusalamov et~al.(2023)Abdusalamov, Hillg{\"a}rtner and
  Itskov}]{Abdusalamov2023}
\bibinfo{author}{Abdusalamov, R.}, \bibinfo{author}{Hillg{\"a}rtner, M.},
  \bibinfo{author}{Itskov, M.}, \bibinfo{year}{2023}.
\newblock \bibinfo{title}{Automatic generation of interpretable hyperelastic
  material models by symbolic regression}.
\newblock \bibinfo{journal}{International Journal for Numerical Methods in
  Engineering} \bibinfo{volume}{124}, \bibinfo{pages}{2093--2104}.
\newblock \DOIprefix\doi{10.1002/nme.7203}.
\bibitem[{Avril et~al.(2008)Avril, Bonnet, Bretelle, Gr{\'e}diac, Hild, Ienny,
  Latourte, Lemosse, Pagano, Pagnacco and Pierron}]{Avril2008}
\bibinfo{author}{Avril, S.}, \bibinfo{author}{Bonnet, M.},
  \bibinfo{author}{Bretelle, A.S.}, \bibinfo{author}{Gr{\'e}diac, M.},
  \bibinfo{author}{Hild, F.}, \bibinfo{author}{Ienny, P.},
  \bibinfo{author}{Latourte, F.}, \bibinfo{author}{Lemosse, D.},
  \bibinfo{author}{Pagano, S.}, \bibinfo{author}{Pagnacco, E.},
  \bibinfo{author}{Pierron, F.}, \bibinfo{year}{2008}.
\newblock \bibinfo{title}{Overview of identification methods of mechanical
  parameters based on full-field measurements}.
\newblock \bibinfo{journal}{Experimental Mechanics} \bibinfo{volume}{48},
  \bibinfo{pages}{381--402}.
\newblock \DOIprefix\doi{10.1007/s11340-008-9148-y}.
\bibitem[{Ball(1976)}]{Ball1976}
\bibinfo{author}{Ball, J.M.}, \bibinfo{year}{1976}.
\newblock \bibinfo{title}{Convexity conditions and existence theorems in
  nonlinear elasticity}.
\newblock \bibinfo{journal}{Archive for Rational Mechanics and Analysis}
  \bibinfo{volume}{63}, \bibinfo{pages}{337--403}.
\newblock \DOIprefix\doi{10.1007/BF00279992}.
\bibitem[{Bertoldi et~al.(2017)Bertoldi, Vitelli, Christensen and van
  Hecke}]{Bertoldi2017}
\bibinfo{author}{Bertoldi, K.}, \bibinfo{author}{Vitelli, V.},
  \bibinfo{author}{Christensen, J.}, \bibinfo{author}{van Hecke, M.},
  \bibinfo{year}{2017}.
\newblock \bibinfo{title}{Flexible mechanical metamaterials}.
\newblock \bibinfo{journal}{Nature Reviews Materials} \bibinfo{volume}{2},
  \bibinfo{pages}{17066}.
\newblock \DOIprefix\doi{10.1038/natrevmats.2017.66}.
\bibitem[{Blaber et~al.(2015)Blaber, Adair and Antoniou}]{Blaber2015}
\bibinfo{author}{Blaber, J.}, \bibinfo{author}{Adair, B.},
  \bibinfo{author}{Antoniou, A.}, \bibinfo{year}{2015}.
\newblock \bibinfo{title}{{Ncorr}: open-source {2D} digital image correlation
  {MATLAB} software}.
\newblock \bibinfo{journal}{Experimental Mechanics} \bibinfo{volume}{55},
  \bibinfo{pages}{1105--1122}.
\newblock \DOIprefix\doi{10.1007/s11340-015-0009-1}.
\bibitem[{Blacklow et~al.(2019)Blacklow, Li, Freedman, Zeidi, Chen and
  Mooney}]{Blacklow2019}
\bibinfo{author}{Blacklow, S.O.}, \bibinfo{author}{Li, J.},
  \bibinfo{author}{Freedman, B.R.}, \bibinfo{author}{Zeidi, M.},
  \bibinfo{author}{Chen, C.}, \bibinfo{author}{Mooney, D.J.},
  \bibinfo{year}{2019}.
\newblock \bibinfo{title}{Bioinspired mechanically active adhesive dressings to
  accelerate wound closure}.
\newblock \bibinfo{journal}{Science Advances} \bibinfo{volume}{5},
  \bibinfo{pages}{eaaw3963}.
\newblock \DOIprefix\doi{10.1126/sciadv.aaw3963}.
\bibitem[{Bonet et~al.(2015)Bonet, Gil and Ortigosa}]{Bonet2015}
\bibinfo{author}{Bonet, J.}, \bibinfo{author}{Gil, A.J.},
  \bibinfo{author}{Ortigosa, R.}, \bibinfo{year}{2015}.
\newblock \bibinfo{title}{A computational framework for polyconvex large strain
  elasticity}.
\newblock \bibinfo{journal}{Computer Methods in Applied Mechanics and
  Engineering} \bibinfo{volume}{283}, \bibinfo{pages}{1061--1094}.
\newblock \DOIprefix\doi{10.1016/j.cma.2014.10.002}.
\bibitem[{Bourdyot et~al.(2026)Bourdyot, Compans, Langlois, Smaniotto, Baranger
  and Jailin}]{Bourdyot2026}
\bibinfo{author}{Bourdyot, M.}, \bibinfo{author}{Compans, M.},
  \bibinfo{author}{Langlois, R.}, \bibinfo{author}{Smaniotto, B.},
  \bibinfo{author}{Baranger, E.}, \bibinfo{author}{Jailin, C.},
  \bibinfo{year}{2026}.
\newblock \bibinfo{title}{Learning a hyperelastic constitutive model from {3D}
  experimental data}.
\newblock \bibinfo{journal}{Computer Methods in Applied Mechanics and
  Engineering} \bibinfo{volume}{450}, \bibinfo{pages}{118592}.
\newblock \DOIprefix\doi{10.1016/j.cma.2025.118592}.
\bibitem[{Chansoria et~al.(2024)Chansoria, Chaudhari, Etter, Bonacquisti,
  Heavey, Le, Maruthamuthu, Kussatz, Blackwell, Jasiewicz, Sellers, Maile,
  Wallet, Egan and Nguyen}]{Chansoria2024}
\bibinfo{author}{Chansoria, P.}, \bibinfo{author}{Chaudhari, A.},
  \bibinfo{author}{Etter, E.L.}, \bibinfo{author}{Bonacquisti, E.E.},
  \bibinfo{author}{Heavey, M.K.}, \bibinfo{author}{Le, J.},
  \bibinfo{author}{Maruthamuthu, M.K.}, \bibinfo{author}{Kussatz, C.C.},
  \bibinfo{author}{Blackwell, J.}, \bibinfo{author}{Jasiewicz, N.E.},
  \bibinfo{author}{Sellers, R.S.}, \bibinfo{author}{Maile, R.},
  \bibinfo{author}{Wallet, S.M.}, \bibinfo{author}{Egan, T.M.},
  \bibinfo{author}{Nguyen, J.}, \bibinfo{year}{2024}.
\newblock \bibinfo{title}{Instantly adhesive and ultra-elastic patches for
  dynamic organ and wound repair}.
\newblock \bibinfo{journal}{Nature Communications} \bibinfo{volume}{15},
  \bibinfo{pages}{4720}.
\newblock \DOIprefix\doi{10.1038/s41467-024-48980-0}.
\bibitem[{Connolly et~al.(2017)Connolly, Walsh and Bertoldi}]{Connolly2017}
\bibinfo{author}{Connolly, F.}, \bibinfo{author}{Walsh, C.J.},
  \bibinfo{author}{Bertoldi, K.}, \bibinfo{year}{2017}.
\newblock \bibinfo{title}{Automatic design of fiber-reinforced soft actuators
  for trajectory matching}.
\newblock \bibinfo{journal}{Proceedings of the National Academy of Sciences}
  \bibinfo{volume}{114}, \bibinfo{pages}{51--56}.
\newblock \DOIprefix\doi{10.1073/pnas.1615140114}.
\bibitem[{Cordero et~al.(2016)Cordero, Hern{\'a}ndez-Gasc{\'o}n, Pascual,
  Bell{\'o}n, Calvo and Pe{\~n}a}]{Cordero2016}
\bibinfo{author}{Cordero, A.}, \bibinfo{author}{Hern{\'a}ndez-Gasc{\'o}n, B.},
  \bibinfo{author}{Pascual, G.}, \bibinfo{author}{Bell{\'o}n, J.M.},
  \bibinfo{author}{Calvo, B.}, \bibinfo{author}{Pe{\~n}a, E.},
  \bibinfo{year}{2016}.
\newblock \bibinfo{title}{Biaxial mechanical evaluation of absorbable and
  nonabsorbable synthetic surgical meshes used for hernia repair: physiological
  loads modify anisotropy response}.
\newblock \bibinfo{journal}{Annals of Biomedical Engineering}
  \bibinfo{volume}{44}, \bibinfo{pages}{2181--2188}.
\newblock \DOIprefix\doi{10.1007/s10439-015-1503-4}.
\bibitem[{Dal et~al.(2023)Dal, Aksu~Denli, A{\c c}an and Kaliske}]{Dal2023}
\bibinfo{author}{Dal, H.}, \bibinfo{author}{Aksu~Denli, F.},
  \bibinfo{author}{A{\c c}an, A.K.}, \bibinfo{author}{Kaliske, M.},
  \bibinfo{year}{2023}.
\newblock \bibinfo{title}{Data-driven hyperelasticity, {Part I}: a canonical
  isotropic formulation for rubberlike materials}.
\newblock \bibinfo{journal}{Journal of the Mechanics and Physics of Solids}
  \bibinfo{volume}{179}, \bibinfo{pages}{105381}.
\newblock \DOIprefix\doi{10.1016/j.jmps.2023.105381}.
\bibitem[{Dillard et~al.(2018)Dillard, Mukherjee, Karnal, Batra and
  Frechette}]{Dillard2018}
\bibinfo{author}{Dillard, D.A.}, \bibinfo{author}{Mukherjee, B.},
  \bibinfo{author}{Karnal, P.}, \bibinfo{author}{Batra, R.C.},
  \bibinfo{author}{Frechette, J.}, \bibinfo{year}{2018}.
\newblock \bibinfo{title}{A review of {Winkler's} foundation and its profound
  influence on adhesion and soft matter applications}.
\newblock \bibinfo{journal}{Soft Matter} \bibinfo{volume}{14},
  \bibinfo{pages}{3669--3683}.
\newblock \DOIprefix\doi{10.1039/C7SM02062G}.
\bibitem[{Ehret and Itskov(2007)}]{Ehret2007}
\bibinfo{author}{Ehret, A.E.}, \bibinfo{author}{Itskov, M.},
  \bibinfo{year}{2007}.
\newblock \bibinfo{title}{A polyconvex hyperelastic model for fiber-reinforced
  materials in application to soft tissues}.
\newblock \bibinfo{journal}{Journal of Materials Science} \bibinfo{volume}{42},
  \bibinfo{pages}{8853--8863}.
\newblock \DOIprefix\doi{10.1007/s10853-007-1812-6}.
\bibitem[{Flaschel et~al.(2022)Flaschel, Kumar and De~Lorenzis}]{Flaschel2022}
\bibinfo{author}{Flaschel, M.}, \bibinfo{author}{Kumar, S.},
  \bibinfo{author}{De~Lorenzis, L.}, \bibinfo{year}{2022}.
\newblock \bibinfo{title}{Discovering plasticity models without stress data}.
\newblock \bibinfo{journal}{npj Computational Materials} \bibinfo{volume}{8},
  \bibinfo{pages}{91}.
\newblock \DOIprefix\doi{10.1038/s41524-022-00752-4}.
\bibitem[{Flaschel et~al.(2026)Flaschel, Moreno-Mateos, Wiesheier, Steinmann
  and Kuhl}]{Flaschel2026}
\bibinfo{author}{Flaschel, M.}, \bibinfo{author}{Moreno-Mateos, M.A.},
  \bibinfo{author}{Wiesheier, S.}, \bibinfo{author}{Steinmann, P.},
  \bibinfo{author}{Kuhl, E.}, \bibinfo{year}{2026}.
\newblock \bibinfo{title}{Unsupervised material fingerprinting: ultra-fast
  hyperelastic model discovery from full-field experimental measurements}.
\newblock \bibinfo{journal}{Computer Methods in Applied Mechanics and
  Engineering} \bibinfo{volume}{461}, \bibinfo{pages}{119256}.
\newblock \DOIprefix\doi{10.1016/j.cma.2026.119256}.
\bibitem[{Fomovsky et~al.(2012)Fomovsky, Clark, Parker, Ailawadi and
  Holmes}]{Fomovsky2012}
\bibinfo{author}{Fomovsky, G.M.}, \bibinfo{author}{Clark, S.A.},
  \bibinfo{author}{Parker, K.M.}, \bibinfo{author}{Ailawadi, G.},
  \bibinfo{author}{Holmes, J.W.}, \bibinfo{year}{2012}.
\newblock \bibinfo{title}{Anisotropic reinforcement of acute anteroapical
  infarcts improves pump function}.
\newblock \bibinfo{journal}{Circulation: Heart Failure} \bibinfo{volume}{5},
  \bibinfo{pages}{515--522}.
\newblock \DOIprefix\doi{10.1161/CIRCHEARTFAILURE.111.965731}.
\bibitem[{Frankel et~al.(2020)Frankel, Jones and Swiler}]{Frankel2020}
\bibinfo{author}{Frankel, A.L.}, \bibinfo{author}{Jones, R.E.},
  \bibinfo{author}{Swiler, L.P.}, \bibinfo{year}{2020}.
\newblock \bibinfo{title}{Tensor basis {Gaussian} process models of
  hyperelastic materials}.
\newblock \bibinfo{journal}{Journal of Machine Learning for Modeling and
  Computing} \bibinfo{volume}{1}, \bibinfo{pages}{1--17}.
\newblock \DOIprefix\doi{10.1615/jmachlearnmodelcomput.2020033325}.
\bibitem[{Fuhg et~al.(2022)Fuhg, Bouklas and Jones}]{Fuhg2022}
\bibinfo{author}{Fuhg, J.N.}, \bibinfo{author}{Bouklas, N.},
  \bibinfo{author}{Jones, R.E.}, \bibinfo{year}{2022}.
\newblock \bibinfo{title}{Learning hyperelastic anisotropy from data via a
  tensor basis neural network}.
\newblock \bibinfo{journal}{Journal of the Mechanics and Physics of Solids}
  \bibinfo{volume}{168}, \bibinfo{pages}{105022}.
\newblock \DOIprefix\doi{10.1016/j.jmps.2022.105022}.
\bibitem[{Gr{\'e}diac et~al.(2006)Gr{\'e}diac, Pierron, Avril and
  Toussaint}]{Grediac2006}
\bibinfo{author}{Gr{\'e}diac, M.}, \bibinfo{author}{Pierron, F.},
  \bibinfo{author}{Avril, S.}, \bibinfo{author}{Toussaint, E.},
  \bibinfo{year}{2006}.
\newblock \bibinfo{title}{The virtual fields method for extracting constitutive
  parameters from full-field measurements: a review}.
\newblock \bibinfo{journal}{Strain} \bibinfo{volume}{42},
  \bibinfo{pages}{233--253}.
\newblock \DOIprefix\doi{10.1111/j.1475-1305.2006.tb01504.x}.
\bibitem[{Gurtner et~al.(2011)Gurtner, Dauskardt, Wong, Bhatt, Wu, Vial,
  Padois, Korman and Longaker}]{Gurtner2011}
\bibinfo{author}{Gurtner, G.C.}, \bibinfo{author}{Dauskardt, R.H.},
  \bibinfo{author}{Wong, V.W.}, \bibinfo{author}{Bhatt, K.A.},
  \bibinfo{author}{Wu, K.}, \bibinfo{author}{Vial, I.N.},
  \bibinfo{author}{Padois, K.}, \bibinfo{author}{Korman, J.M.},
  \bibinfo{author}{Longaker, M.T.}, \bibinfo{year}{2011}.
\newblock \bibinfo{title}{Improving cutaneous scar formation by controlling the
  mechanical environment: large animal and phase {I} studies}.
\newblock \bibinfo{journal}{Annals of Surgery} \bibinfo{volume}{254},
  \bibinfo{pages}{217--225}.
\newblock \DOIprefix\doi{10.1097/SLA.0b013e318220b159}.
\bibitem[{Hern{\'a}ndez-Gasc{\'o}n et~al.(2011)Hern{\'a}ndez-Gasc{\'o}n,
  Pe{\~n}a, Melero, Pascual, Doblar{\'e}, Ginebra, Bell{\'o}n and
  Calvo}]{Hernandez2011}
\bibinfo{author}{Hern{\'a}ndez-Gasc{\'o}n, B.}, \bibinfo{author}{Pe{\~n}a, E.},
  \bibinfo{author}{Melero, H.}, \bibinfo{author}{Pascual, G.},
  \bibinfo{author}{Doblar{\'e}, M.}, \bibinfo{author}{Ginebra, M.P.},
  \bibinfo{author}{Bell{\'o}n, J.M.}, \bibinfo{author}{Calvo, B.},
  \bibinfo{year}{2011}.
\newblock \bibinfo{title}{Mechanical behaviour of synthetic surgical meshes:
  finite element simulation of the herniated abdominal wall}.
\newblock \bibinfo{journal}{Acta Biomaterialia} \bibinfo{volume}{7},
  \bibinfo{pages}{3905--3913}.
\newblock \DOIprefix\doi{10.1016/j.actbio.2011.06.033}.
\bibitem[{Hild and Roux(2006)}]{Hild2006}
\bibinfo{author}{Hild, F.}, \bibinfo{author}{Roux, S.}, \bibinfo{year}{2006}.
\newblock \bibinfo{title}{Digital image correlation: from displacement
  measurement to identification of elastic properties---a review}.
\newblock \bibinfo{journal}{Strain} \bibinfo{volume}{42},
  \bibinfo{pages}{69--80}.
\newblock \DOIprefix\doi{10.1111/j.1475-1305.2006.00258.x}.
\bibitem[{Holzapfel(2000)}]{HolzapfelBook2000}
\bibinfo{author}{Holzapfel, G.A.}, \bibinfo{year}{2000}.
\newblock \bibinfo{title}{Nonlinear Solid Mechanics: A Continuum Approach for
  Engineering}.
\newblock \bibinfo{publisher}{John Wiley \& Sons},
  \bibinfo{address}{Chichester}.
\bibitem[{Holzapfel et~al.(2000)Holzapfel, Gasser and Ogden}]{Holzapfel2000}
\bibinfo{author}{Holzapfel, G.A.}, \bibinfo{author}{Gasser, T.C.},
  \bibinfo{author}{Ogden, R.W.}, \bibinfo{year}{2000}.
\newblock \bibinfo{title}{A new constitutive framework for arterial wall
  mechanics and a comparative study of material models}.
\newblock \bibinfo{journal}{Journal of Elasticity} \bibinfo{volume}{61},
  \bibinfo{pages}{1--48}.
\newblock \DOIprefix\doi{10.1023/A:1010835316564}.
\bibitem[{Kalina et~al.(2025)Kalina, Brummund, Sun and
  K{\"a}stner}]{Kalina2025}
\bibinfo{author}{Kalina, K.A.}, \bibinfo{author}{Brummund, J.},
  \bibinfo{author}{Sun, W.}, \bibinfo{author}{K{\"a}stner, M.},
  \bibinfo{year}{2025}.
\newblock \bibinfo{title}{Neural networks meet anisotropic hyperelasticity: a
  framework based on generalized structure tensors and isotropic tensor
  functions}.
\newblock \bibinfo{journal}{Computer Methods in Applied Mechanics and
  Engineering} \bibinfo{volume}{437}, \bibinfo{pages}{117725}.
\newblock \DOIprefix\doi{10.1016/j.cma.2024.117725}.
\bibitem[{Kim et~al.(2019)Kim, Baines, Booth, Vasios, Bertoldi and
  Kramer-Bottiglio}]{Kim2019}
\bibinfo{author}{Kim, S.Y.}, \bibinfo{author}{Baines, R.},
  \bibinfo{author}{Booth, J.}, \bibinfo{author}{Vasios, N.},
  \bibinfo{author}{Bertoldi, K.}, \bibinfo{author}{Kramer-Bottiglio, R.},
  \bibinfo{year}{2019}.
\newblock \bibinfo{title}{Reconfigurable soft body trajectories using
  unidirectionally stretchable composite laminae}.
\newblock \bibinfo{journal}{Nature Communications} \bibinfo{volume}{10},
  \bibinfo{pages}{3464}.
\newblock \DOIprefix\doi{10.1038/s41467-019-11294-7}.
\bibitem[{Kirchdoerfer and Ortiz(2016)}]{Kirchdoerfer2016}
\bibinfo{author}{Kirchdoerfer, T.}, \bibinfo{author}{Ortiz, M.},
  \bibinfo{year}{2016}.
\newblock \bibinfo{title}{Data-driven computational mechanics}.
\newblock \bibinfo{journal}{Computer Methods in Applied Mechanics and
  Engineering} \bibinfo{volume}{304}, \bibinfo{pages}{81--101}.
\newblock \DOIprefix\doi{10.1016/j.cma.2016.02.001}.
\bibitem[{Klein et~al.(2027)Klein, Kalina, Ortigosa, Mart{\'\i}nez-Frutos,
  K{\"a}stner and Weeger}]{Klein2026}
\bibinfo{author}{Klein, D.K.}, \bibinfo{author}{Kalina, K.A.},
  \bibinfo{author}{Ortigosa, R.}, \bibinfo{author}{Mart{\'\i}nez-Frutos, J.},
  \bibinfo{author}{K{\"a}stner, M.}, \bibinfo{author}{Weeger, O.},
  \bibinfo{year}{2027}.
\newblock \bibinfo{title}{Polyconvex anisotropic hyperelasticity via group
  symmetrization}.
\newblock \bibinfo{journal}{Journal of the Mechanics and Physics of Solids}
  \bibinfo{volume}{218}, \bibinfo{pages}{106815}.
\newblock \DOIprefix\doi{10.1016/j.jmps.2026.106815}.
\bibitem[{Kuhl and Goriely(2024)}]{Kuhl2024I2}
\bibinfo{author}{Kuhl, E.}, \bibinfo{author}{Goriely, A.},
  \bibinfo{year}{2024}.
\newblock \bibinfo{title}{{I} too {$\heartsuit\,I_2$}: a new class of
  hyperelastic isotropic incompressible models based solely on the second
  invariant}.
\newblock \bibinfo{journal}{Journal of the Mechanics and Physics of Solids}
  \bibinfo{volume}{188}, \bibinfo{pages}{105670}.
\newblock \DOIprefix\doi{10.1016/j.jmps.2024.105670}.
\bibitem[{Lecompte et~al.(2007)Lecompte, Smits, Sol, Vantomme and
  Van~Hemelrijck}]{Lecompte2007}
\bibinfo{author}{Lecompte, D.}, \bibinfo{author}{Smits, A.},
  \bibinfo{author}{Sol, H.}, \bibinfo{author}{Vantomme, J.},
  \bibinfo{author}{Van~Hemelrijck, D.}, \bibinfo{year}{2007}.
\newblock \bibinfo{title}{Mixed numerical--experimental technique for
  orthotropic parameter identification using biaxial tensile tests on cruciform
  specimens}.
\newblock \bibinfo{journal}{International Journal of Solids and Structures}
  \bibinfo{volume}{44}, \bibinfo{pages}{1643--1656}.
\newblock \DOIprefix\doi{10.1016/j.ijsolstr.2006.06.050}.
\bibitem[{Li et~al.(2017)Li, Celiz, Yang, Yang, Wamala, Whyte, Seo, Vasilyev,
  Vlassak, Suo and Mooney}]{Li2017}
\bibinfo{author}{Li, J.}, \bibinfo{author}{Celiz, A.D.}, \bibinfo{author}{Yang,
  J.}, \bibinfo{author}{Yang, Q.}, \bibinfo{author}{Wamala, I.},
  \bibinfo{author}{Whyte, W.}, \bibinfo{author}{Seo, B.R.},
  \bibinfo{author}{Vasilyev, N.V.}, \bibinfo{author}{Vlassak, J.J.},
  \bibinfo{author}{Suo, Z.}, \bibinfo{author}{Mooney, D.J.},
  \bibinfo{year}{2017}.
\newblock \bibinfo{title}{Tough adhesives for diverse wet surfaces}.
\newblock \bibinfo{journal}{Science} \bibinfo{volume}{357},
  \bibinfo{pages}{378--381}.
\newblock \DOIprefix\doi{10.1126/science.aah6362}.
\bibitem[{Ling et~al.(2022)Ling, Pang, Liu, Page, Xu, Zhao, Stalla, Xie, Zhang
  and Yan}]{Ling2022}
\bibinfo{author}{Ling, Y.}, \bibinfo{author}{Pang, W.}, \bibinfo{author}{Liu,
  J.}, \bibinfo{author}{Page, M.}, \bibinfo{author}{Xu, Y.},
  \bibinfo{author}{Zhao, G.}, \bibinfo{author}{Stalla, D.},
  \bibinfo{author}{Xie, J.}, \bibinfo{author}{Zhang, Y.}, \bibinfo{author}{Yan,
  Z.}, \bibinfo{year}{2022}.
\newblock \bibinfo{title}{Bioinspired elastomer composites with programmed
  mechanical and electrical anisotropies}.
\newblock \bibinfo{journal}{Nature Communications} \bibinfo{volume}{13},
  \bibinfo{pages}{524}.
\newblock \DOIprefix\doi{10.1038/s41467-022-28185-z}.
\bibitem[{Linka et~al.(2021)Linka, Hillg{\"a}rtner, Abdolazizi, Aydin, Itskov
  and Cyron}]{Linka2021}
\bibinfo{author}{Linka, K.}, \bibinfo{author}{Hillg{\"a}rtner, M.},
  \bibinfo{author}{Abdolazizi, K.P.}, \bibinfo{author}{Aydin, R.C.},
  \bibinfo{author}{Itskov, M.}, \bibinfo{author}{Cyron, C.J.},
  \bibinfo{year}{2021}.
\newblock \bibinfo{title}{Constitutive artificial neural networks: a fast and
  general approach to predictive data-driven constitutive modeling by deep
  learning}.
\newblock \bibinfo{journal}{Journal of Computational Physics}
  \bibinfo{volume}{429}, \bibinfo{pages}{110010}.
\newblock \DOIprefix\doi{10.1016/j.jcp.2020.110010}.
\bibitem[{Lubowiecka(2015)}]{Lubowiecka2015}
\bibinfo{author}{Lubowiecka, I.}, \bibinfo{year}{2015}.
\newblock \bibinfo{title}{Behaviour of orthotropic surgical implant in hernia
  repair due to the material orientation and abdomen surface deformation}.
\newblock \bibinfo{journal}{Computer Methods in Biomechanics and Biomedical
  Engineering} \bibinfo{volume}{18}, \bibinfo{pages}{223--232}.
\newblock \DOIprefix\doi{10.1080/10255842.2013.789102}.
\bibitem[{Mascharak et~al.(2021)Mascharak, {desJardins-Park}, Davitt, Griffin,
  Borrelli, Moore, Chen, Duoto, Chinta, Foster, Shen, Januszyk, Kwon, Wernig,
  Wan, Lorenz, Gurtner and Longaker}]{Mascharak2021}
\bibinfo{author}{Mascharak, S.}, \bibinfo{author}{{desJardins-Park}, H.E.},
  \bibinfo{author}{Davitt, M.F.}, \bibinfo{author}{Griffin, M.},
  \bibinfo{author}{Borrelli, M.R.}, \bibinfo{author}{Moore, A.L.},
  \bibinfo{author}{Chen, K.}, \bibinfo{author}{Duoto, B.},
  \bibinfo{author}{Chinta, M.}, \bibinfo{author}{Foster, D.S.},
  \bibinfo{author}{Shen, A.H.}, \bibinfo{author}{Januszyk, M.},
  \bibinfo{author}{Kwon, S.H.}, \bibinfo{author}{Wernig, G.},
  \bibinfo{author}{Wan, D.C.}, \bibinfo{author}{Lorenz, H.P.},
  \bibinfo{author}{Gurtner, G.C.}, \bibinfo{author}{Longaker, M.T.},
  \bibinfo{year}{2021}.
\newblock \bibinfo{title}{Preventing {Engrailed-1} activation in fibroblasts
  yields wound regeneration without scarring}.
\newblock \bibinfo{journal}{Science} \bibinfo{volume}{372},
  \bibinfo{pages}{eaba2374}.
\newblock \DOIprefix\doi{10.1126/science.aba2374}.
\bibitem[{Merodio and Ogden(2006)}]{Merodio2006}
\bibinfo{author}{Merodio, J.}, \bibinfo{author}{Ogden, R.W.},
  \bibinfo{year}{2006}.
\newblock \bibinfo{title}{The influence of the invariant {$I_8$} on the
  stress--deformation and ellipticity characteristics of doubly
  fiber-reinforced non-linearly elastic solids}.
\newblock \bibinfo{journal}{International Journal of Non-Linear Mechanics}
  \bibinfo{volume}{41}, \bibinfo{pages}{556--563}.
\newblock \DOIprefix\doi{10.1016/j.ijnonlinmec.2006.02.001}.
\bibitem[{Mo et~al.(2022)Mo, Long and Raney}]{Mo2022}
\bibinfo{author}{Mo, C.}, \bibinfo{author}{Long, H.}, \bibinfo{author}{Raney,
  J.R.}, \bibinfo{year}{2022}.
\newblock \bibinfo{title}{Tough, aorta-inspired soft composites}.
\newblock \bibinfo{journal}{Proceedings of the National Academy of Sciences}
  \bibinfo{volume}{119}, \bibinfo{pages}{e2123497119}.
\newblock \DOIprefix\doi{10.1073/pnas.2123497119}.
\bibitem[{Moreno-Mateos and Steinmann(2024)}]{Moreno2024}
\bibinfo{author}{Moreno-Mateos, M.A.}, \bibinfo{author}{Steinmann, P.},
  \bibinfo{year}{2024}.
\newblock \bibinfo{title}{Crosslinking degree variations enable programming and
  controlling soft fracture via sideways cracking}.
\newblock \bibinfo{journal}{npj Computational Materials} \bibinfo{volume}{10},
  \bibinfo{pages}{282}.
\newblock \DOIprefix\doi{10.1038/s41524-024-01489-y}.
\bibitem[{Moreno-Mateos et~al.(2025)Moreno-Mateos, Wiesheier, Esmaeili, Hossain
  and Steinmann}]{Moreno2025}
\bibinfo{author}{Moreno-Mateos, M.A.}, \bibinfo{author}{Wiesheier, S.},
  \bibinfo{author}{Esmaeili, A.}, \bibinfo{author}{Hossain, M.},
  \bibinfo{author}{Steinmann, P.}, \bibinfo{year}{2025}.
\newblock \bibinfo{title}{Biaxial characterization of soft elastomers:
  experiments and data-adaptive configurational forces for fracture}.
\newblock \bibinfo{journal}{Journal of the Mechanics and Physics of Solids}
  \bibinfo{volume}{205}, \bibinfo{pages}{106339}.
\newblock \DOIprefix\doi{10.1016/j.jmps.2025.106339}.
\bibitem[{Moreno-Mateos et~al.(2027)Moreno-Mateos, Wiesheier, Steinmann and
  Kuhl}]{Moreno2027Splines}
\bibinfo{author}{Moreno-Mateos, M.A.}, \bibinfo{author}{Wiesheier, S.},
  \bibinfo{author}{Steinmann, P.}, \bibinfo{author}{Kuhl, E.},
  \bibinfo{year}{2027}.
\newblock \bibinfo{title}{Learning ultra-compressible hyperelasticity with
  splines: constitutive asymmetries and non-unique representations}.
\newblock \bibinfo{journal}{Journal of the Mechanics and Physics of Solids}
  \bibinfo{volume}{218}, \bibinfo{pages}{106827}.
\newblock \DOIprefix\doi{10.1016/j.jmps.2026.106827}.
\bibitem[{Pan et~al.(2009)Pan, Qian, Xie and Asundi}]{Pan2009}
\bibinfo{author}{Pan, B.}, \bibinfo{author}{Qian, K.}, \bibinfo{author}{Xie,
  H.}, \bibinfo{author}{Asundi, A.}, \bibinfo{year}{2009}.
\newblock \bibinfo{title}{Two-dimensional digital image correlation for
  in-plane displacement and strain measurement: a review}.
\newblock \bibinfo{journal}{Measurement Science and Technology}
  \bibinfo{volume}{20}, \bibinfo{pages}{062001}.
\newblock \DOIprefix\doi{10.1088/0957-0233/20/6/062001}.
\bibitem[{Riemer et~al.(2026)Riemer, Brummund, Kalina, Milor, Damma{\ss} and
  K{\"a}stner}]{Riemer2026}
\bibinfo{author}{Riemer, B.M.}, \bibinfo{author}{Brummund, J.},
  \bibinfo{author}{Kalina, K.A.}, \bibinfo{author}{Milor, A.H.G.},
  \bibinfo{author}{Damma{\ss}, F.}, \bibinfo{author}{K{\"a}stner, M.},
  \bibinfo{year}{2026}.
\newblock \bibinfo{title}{Construction of minimal integrity bases for
  anisotropic hyperelasticity via structural tensors}.
\newblock \bibinfo{journal}{Journal of the Mechanics and Physics of Solids}
  \bibinfo{volume}{216}, \bibinfo{pages}{106763}.
\newblock \DOIprefix\doi{10.1016/j.jmps.2026.106763}.
\bibitem[{Roche et~al.(2017)Roche, Horvath, Wamala, Alazmani, Song, Whyte,
  Machaidze, Payne, Weaver, Fishbein, Kuebler, Vasilyev, Mooney, Pigula and
  Walsh}]{Roche2017}
\bibinfo{author}{Roche, E.T.}, \bibinfo{author}{Horvath, M.A.},
  \bibinfo{author}{Wamala, I.}, \bibinfo{author}{Alazmani, A.},
  \bibinfo{author}{Song, S.E.}, \bibinfo{author}{Whyte, W.},
  \bibinfo{author}{Machaidze, Z.}, \bibinfo{author}{Payne, C.J.},
  \bibinfo{author}{Weaver, J.C.}, \bibinfo{author}{Fishbein, G.},
  \bibinfo{author}{Kuebler, J.}, \bibinfo{author}{Vasilyev, N.V.},
  \bibinfo{author}{Mooney, D.J.}, \bibinfo{author}{Pigula, F.A.},
  \bibinfo{author}{Walsh, C.J.}, \bibinfo{year}{2017}.
\newblock \bibinfo{title}{Soft robotic sleeve supports heart function}.
\newblock \bibinfo{journal}{Science Translational Medicine}
  \bibinfo{volume}{9}, \bibinfo{pages}{eaaf3925}.
\newblock \DOIprefix\doi{10.1126/scitranslmed.aaf3925}.
\bibitem[{Rus and Tolley(2015)}]{Rus2015}
\bibinfo{author}{Rus, D.}, \bibinfo{author}{Tolley, M.T.},
  \bibinfo{year}{2015}.
\newblock \bibinfo{title}{Design, fabrication and control of soft robots}.
\newblock \bibinfo{journal}{Nature} \bibinfo{volume}{521},
  \bibinfo{pages}{467--475}.
\newblock \DOIprefix\doi{10.1038/nature14543}.
\bibitem[{Schr{\"o}der et~al.(2005)Schr{\"o}der, Neff and
  Balzani}]{Schroeder2005}
\bibinfo{author}{Schr{\"o}der, J.}, \bibinfo{author}{Neff, P.},
  \bibinfo{author}{Balzani, D.}, \bibinfo{year}{2005}.
\newblock \bibinfo{title}{A variational approach for materially stable
  anisotropic hyperelasticity}.
\newblock \bibinfo{journal}{International Journal of Solids and Structures}
  \bibinfo{volume}{42}, \bibinfo{pages}{4352--4371}.
\newblock \DOIprefix\doi{10.1016/j.ijsolstr.2004.11.021}.
\bibitem[{Schr{\"o}der et~al.(2008)Schr{\"o}der, Neff and
  Ebbing}]{Schroeder2008}
\bibinfo{author}{Schr{\"o}der, J.}, \bibinfo{author}{Neff, P.},
  \bibinfo{author}{Ebbing, V.}, \bibinfo{year}{2008}.
\newblock \bibinfo{title}{Anisotropic polyconvex energies on the basis of
  crystallographic motivated structural tensors}.
\newblock \bibinfo{journal}{Journal of the Mechanics and Physics of Solids}
  \bibinfo{volume}{56}, \bibinfo{pages}{3486--3506}.
\newblock \DOIprefix\doi{10.1016/j.jmps.2008.08.008}.
\bibitem[{Si{\'e}fert et~al.(2019)Si{\'e}fert, Reyssat, Bico and
  Roman}]{Siefert2019}
\bibinfo{author}{Si{\'e}fert, E.}, \bibinfo{author}{Reyssat, E.},
  \bibinfo{author}{Bico, J.}, \bibinfo{author}{Roman, B.},
  \bibinfo{year}{2019}.
\newblock \bibinfo{title}{Bio-inspired pneumatic shape-morphing elastomers}.
\newblock \bibinfo{journal}{Nature Materials} \bibinfo{volume}{18},
  \bibinfo{pages}{24--28}.
\newblock \DOIprefix\doi{10.1038/s41563-018-0219-x}.
\bibitem[{Sussman and Bathe(2009)}]{Sussman2009}
\bibinfo{author}{Sussman, T.}, \bibinfo{author}{Bathe, K.J.},
  \bibinfo{year}{2009}.
\newblock \bibinfo{title}{A model of incompressible isotropic hyperelastic
  material behavior using spline interpolations of tension--compression test
  data}.
\newblock \bibinfo{journal}{Communications in Numerical Methods in Engineering}
  \bibinfo{volume}{25}, \bibinfo{pages}{53--63}.
\newblock \DOIprefix\doi{10.1002/cnm.1105}.
\bibitem[{Sutton et~al.(2009)Sutton, Orteu and Schreier}]{Sutton2009}
\bibinfo{author}{Sutton, M.A.}, \bibinfo{author}{Orteu, J.J.},
  \bibinfo{author}{Schreier, H.W.}, \bibinfo{year}{2009}.
\newblock \bibinfo{title}{Image Correlation for Shape, Motion and Deformation
  Measurements}.
\newblock \bibinfo{publisher}{Springer}, \bibinfo{address}{New York}.
\newblock \DOIprefix\doi{10.1007/978-0-387-78747-3}.
\bibitem[{Sydney~Gladman et~al.(2016)Sydney~Gladman, Matsumoto, Nuzzo,
  Mahadevan and Lewis}]{Gladman2016}
\bibinfo{author}{Sydney~Gladman, A.}, \bibinfo{author}{Matsumoto, E.A.},
  \bibinfo{author}{Nuzzo, R.G.}, \bibinfo{author}{Mahadevan, L.},
  \bibinfo{author}{Lewis, J.A.}, \bibinfo{year}{2016}.
\newblock \bibinfo{title}{Biomimetic {4D} printing}.
\newblock \bibinfo{journal}{Nature Materials} \bibinfo{volume}{15},
  \bibinfo{pages}{413--418}.
\newblock \DOIprefix\doi{10.1038/nmat4544}.
\bibitem[{Ta{\c c} et~al.(2026)Ta{\c c}, Amiri-Hezaveh, Bechtel, Loftin,
  Rausch, Sahli~Costabal and Buganza~Tepole}]{Tac2026}
\bibinfo{author}{Ta{\c c}, V.}, \bibinfo{author}{Amiri-Hezaveh, A.},
  \bibinfo{author}{Bechtel, G.N.}, \bibinfo{author}{Loftin, T.},
  \bibinfo{author}{Rausch, M.K.}, \bibinfo{author}{Sahli~Costabal, F.},
  \bibinfo{author}{Buganza~Tepole, A.}, \bibinfo{year}{2026}.
\newblock \bibinfo{title}{Fully data-driven inverse characterization of
  heterogeneous materials with hyper-network neural {ODEs}}.
\newblock \bibinfo{journal}{npj Computational Materials} \bibinfo{volume}{12},
  \bibinfo{pages}{165}.
\newblock \DOIprefix\doi{10.1038/s41524-026-02027-8}.
\bibitem[{Thakolkaran et~al.(2025)Thakolkaran, Guo, Saini, Peirlinck, Alheit
  and Kumar}]{Thakolkaran2025}
\bibinfo{author}{Thakolkaran, P.}, \bibinfo{author}{Guo, Y.},
  \bibinfo{author}{Saini, S.}, \bibinfo{author}{Peirlinck, M.},
  \bibinfo{author}{Alheit, B.}, \bibinfo{author}{Kumar, S.},
  \bibinfo{year}{2025}.
\newblock \bibinfo{title}{{Can KAN CANs? Input-convex Kolmogorov--Arnold
  networks (KANs)} as hyperelastic constitutive artificial neural networks
  {(CANs)}}.
\newblock \bibinfo{journal}{Computer Methods in Applied Mechanics and
  Engineering} \bibinfo{volume}{443}, \bibinfo{pages}{118089}.
\newblock \DOIprefix\doi{10.1016/j.cma.2025.118089}.
\bibitem[{Theocharidis et~al.(2022)Theocharidis, Yuk, Roh, Wang, Mezghani, Wu,
  Kafanas, Contreras, Sumpio, Li, Wang, Chen, Guo, Jayaswal, Katopodi,
  Kalavros, Nabzdyk, Vlachos, Veves and Zhao}]{Theocharidis2022}
\bibinfo{author}{Theocharidis, G.}, \bibinfo{author}{Yuk, H.},
  \bibinfo{author}{Roh, H.}, \bibinfo{author}{Wang, L.},
  \bibinfo{author}{Mezghani, I.}, \bibinfo{author}{Wu, J.},
  \bibinfo{author}{Kafanas, A.}, \bibinfo{author}{Contreras, M.},
  \bibinfo{author}{Sumpio, B.}, \bibinfo{author}{Li, Z.},
  \bibinfo{author}{Wang, E.}, \bibinfo{author}{Chen, L.}, \bibinfo{author}{Guo,
  C.F.}, \bibinfo{author}{Jayaswal, N.}, \bibinfo{author}{Katopodi, X.L.},
  \bibinfo{author}{Kalavros, N.}, \bibinfo{author}{Nabzdyk, C.S.},
  \bibinfo{author}{Vlachos, I.S.}, \bibinfo{author}{Veves, A.},
  \bibinfo{author}{Zhao, X.}, \bibinfo{year}{2022}.
\newblock \bibinfo{title}{A strain-programmed patch for the healing of diabetic
  wounds}.
\newblock \bibinfo{journal}{Nature Biomedical Engineering} \bibinfo{volume}{6},
  \bibinfo{pages}{1118--1133}.
\newblock \DOIprefix\doi{10.1038/s41551-022-00905-2}.
\bibitem[{Tikeno{\u g}ullar{\i} et~al.(2023)Tikeno{\u g}ullar{\i}, A{\c c}an,
  Kuhl and Dal}]{Tikenogullari2023}
\bibinfo{author}{Tikeno{\u g}ullar{\i}, O.Z.}, \bibinfo{author}{A{\c c}an,
  A.K.}, \bibinfo{author}{Kuhl, E.}, \bibinfo{author}{Dal, H.},
  \bibinfo{year}{2023}.
\newblock \bibinfo{title}{Data-driven hyperelasticity, {Part II}: a canonical
  framework for anisotropic soft biological tissues}.
\newblock \bibinfo{journal}{Journal of the Mechanics and Physics of Solids}
  \bibinfo{volume}{181}, \bibinfo{pages}{105453}.
\newblock \DOIprefix\doi{10.1016/j.jmps.2023.105453}.
\bibitem[{Wiesheier et~al.(2023)Wiesheier, Mergheim and
  Steinmann}]{Wiesheier2023}
\bibinfo{author}{Wiesheier, S.}, \bibinfo{author}{Mergheim, J.},
  \bibinfo{author}{Steinmann, P.}, \bibinfo{year}{2023}.
\newblock \bibinfo{title}{Discrete data-adaptive approximation of hyperelastic
  energy functions}.
\newblock \bibinfo{journal}{Computer Methods in Applied Mechanics and
  Engineering} \bibinfo{volume}{416}, \bibinfo{pages}{116366}.
\newblock \DOIprefix\doi{10.1016/j.cma.2023.116366}.
\bibitem[{Wiesheier et~al.(2024)Wiesheier, Moreno-Mateos and
  Steinmann}]{Wiesheier2024}
\bibinfo{author}{Wiesheier, S.}, \bibinfo{author}{Moreno-Mateos, M.A.},
  \bibinfo{author}{Steinmann, P.}, \bibinfo{year}{2024}.
\newblock \bibinfo{title}{Versatile data-adaptive hyperelastic energy functions
  for soft materials}.
\newblock \bibinfo{journal}{Computer Methods in Applied Mechanics and
  Engineering} \bibinfo{volume}{430}, \bibinfo{pages}{117208}.
\newblock \DOIprefix\doi{10.1016/j.cma.2024.117208}.
\bibitem[{Wiesheier et~al.(2026)Wiesheier, Moreno-Mateos and
  Steinmann}]{Wiesheier2026V}
\bibinfo{author}{Wiesheier, S.}, \bibinfo{author}{Moreno-Mateos, M.A.},
  \bibinfo{author}{Steinmann, P.}, \bibinfo{year}{2026}.
\newblock \bibinfo{title}{Data-adaptive spline-based viscoelasticity for soft
  solids}.
\newblock \bibinfo{journal}{Computer Methods in Applied Mechanics and
  Engineering} \bibinfo{volume}{451}, \bibinfo{pages}{118705}.
\newblock \DOIprefix\doi{10.1016/j.cma.2025.118705}.
\bibitem[{Wong et~al.(2012)Wong, Rustad, Akaishi, Sorkin, Glotzbach, Januszyk,
  Nelson, Levi, Paterno, Vial, Kuang, Longaker and Gurtner}]{Wong2012}
\bibinfo{author}{Wong, V.W.}, \bibinfo{author}{Rustad, K.C.},
  \bibinfo{author}{Akaishi, S.}, \bibinfo{author}{Sorkin, M.},
  \bibinfo{author}{Glotzbach, J.P.}, \bibinfo{author}{Januszyk, M.},
  \bibinfo{author}{Nelson, E.R.}, \bibinfo{author}{Levi, K.},
  \bibinfo{author}{Paterno, J.}, \bibinfo{author}{Vial, I.N.},
  \bibinfo{author}{Kuang, A.A.}, \bibinfo{author}{Longaker, M.T.},
  \bibinfo{author}{Gurtner, G.C.}, \bibinfo{year}{2012}.
\newblock \bibinfo{title}{Focal adhesion kinase links mechanical force to skin
  fibrosis via inflammatory signaling}.
\newblock \bibinfo{journal}{Nature Medicine} \bibinfo{volume}{18},
  \bibinfo{pages}{148--152}.
\newblock \DOIprefix\doi{10.1038/nm.2574}.
\bibitem[{Yang et~al.(2015)Yang, Sherman, Gludovatz, Schaible, Stewart, Ritchie
  and Meyers}]{Yang2015}
\bibinfo{author}{Yang, W.}, \bibinfo{author}{Sherman, V.R.},
  \bibinfo{author}{Gludovatz, B.}, \bibinfo{author}{Schaible, E.},
  \bibinfo{author}{Stewart, P.}, \bibinfo{author}{Ritchie, R.O.},
  \bibinfo{author}{Meyers, M.A.}, \bibinfo{year}{2015}.
\newblock \bibinfo{title}{On the tear resistance of skin}.
\newblock \bibinfo{journal}{Nature Communications} \bibinfo{volume}{6},
  \bibinfo{pages}{6649}.
\newblock \DOIprefix\doi{10.1038/ncomms7649}.
\bibitem[{Yao et~al.(2022)Yao, Mo, Yin, Lou, Wang, Huang, Mao, Chen, Zhao, Pan,
  Huang and Lin}]{Yao2022}
\bibinfo{author}{Yao, G.}, \bibinfo{author}{Mo, X.}, \bibinfo{author}{Yin, C.},
  \bibinfo{author}{Lou, W.}, \bibinfo{author}{Wang, Q.},
  \bibinfo{author}{Huang, S.}, \bibinfo{author}{Mao, L.},
  \bibinfo{author}{Chen, S.}, \bibinfo{author}{Zhao, K.}, \bibinfo{author}{Pan,
  T.}, \bibinfo{author}{Huang, L.}, \bibinfo{author}{Lin, Y.},
  \bibinfo{year}{2022}.
\newblock \bibinfo{title}{A programmable and skin temperature-activated
  electromechanical synergistic dressing for effective wound healing}.
\newblock \bibinfo{journal}{Science Advances} \bibinfo{volume}{8},
  \bibinfo{pages}{eabl8379}.
\newblock \DOIprefix\doi{10.1126/sciadv.abl8379}.

\end{thebibliography}

\clearpage
\phantomsection
\addcontentsline{toc}{section}{Supplementary Information}
\setcounter{figure}{0}
\setcounter{table}{0}
\setcounter{equation}{0}
\renewcommand{\figurename}{Supplementary Figure}
\renewcommand{\theequation}{S\arabic{equation}}
\renewcommand{\theHfigure}{S\arabic{figure}}
\renewcommand{\theHtable}{S\arabic{table}}
\renewcommand{\theHequation}{S\arabic{equation}}

\begin{center}
{\Large\bfseries Supplementary Information\\[8pt] Engineering softness and anisotropy in fiber-reinforced composites: From fabrication to modeling}\par
\vspace{8pt}{\small Simon Wiesheier, Ellen Kuhl, Paul Steinmann, Miguel Angel Moreno-Mateos}
\end{center}

\suppsection{Supplementary Note 1. Compliant reinforcement with two fiber families}
\subsection*{Adding a second family of fibers also allows softness}
\begin{figure}[!htbp]
\centering
\includegraphics[width=0.95\linewidth]{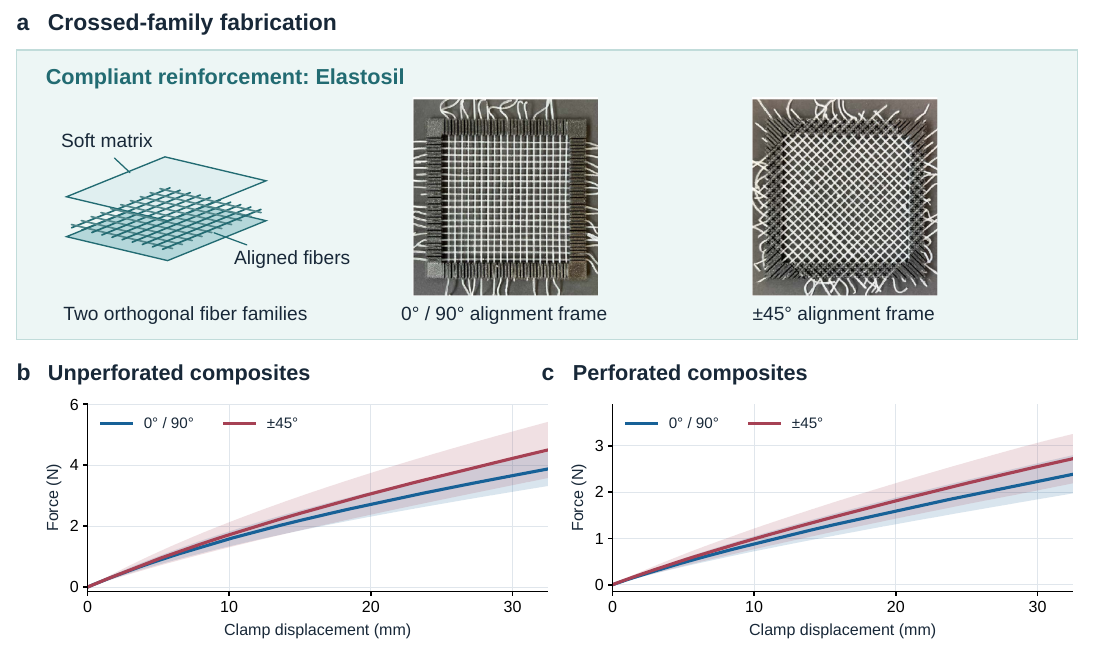}
\caption{\textbf{Crossed-family composites with compliant reinforcement: experimental results.} \textbf{a}, Schematic of two orthogonal fiber families and Elastosil fiber-alignment frames for the 0\degc/90\degc and $\pm45\degc$ architectures. \textbf{b,c}, Mean force--displacement curves of unperforated and perforated specimens, respectively. Shading indicates one sample standard deviation. The single-family results are given in Fig.~1 of the main paper.}
\label{fig:crossed}
\end{figure}

The composites with compliant reinforcement in the main paper remain soft because the fibers themselves are soft and accommodate extension and shortening. This raises a further question: can a second family of fibers provide reinforcement in another direction without losing the low-force response? We examine this question using the same Elastosil fiber and matrix mixtures as in the main paper. We position two orthogonal families in 3D-printed locating frames before casting the matrix. Each family has the nominal fiber diameter and pitch of the single-family composites. The two crossed-family configurations are 0\degc/90\degc and $\pm45\degc$ (Supplementary Fig.~\ref{fig:crossed}a). Four specimens were tested per architecture using the same perforated geometry and loading protocol as the single-family Elastosil specimens.

At \qty{50}{\%} nominal strain (\qty{32.5}{\milli\meter} clamp displacement), the perforated 0\degc/90\degc and $\pm45\degc$ specimens carry 2.39 and \qty{2.72}{\newton}, respectively (Supplementary Fig.~\ref{fig:crossed}c). Both forces lie within the range of 2.26--3.04 N measured for the single-family specimens. The force--displacement responses for the unperforated specimens with two fiber families (Supplementary Fig.~\ref{fig:crossed}b) also lie between those of the loading-aligned and transverse single-family specimens (Fig.~1c of the main paper). Adding a second family therefore also allows for a low-force response in the tested configurations.

\begin{figure}[!htbp]
\centering
\includegraphics[width=\linewidth]{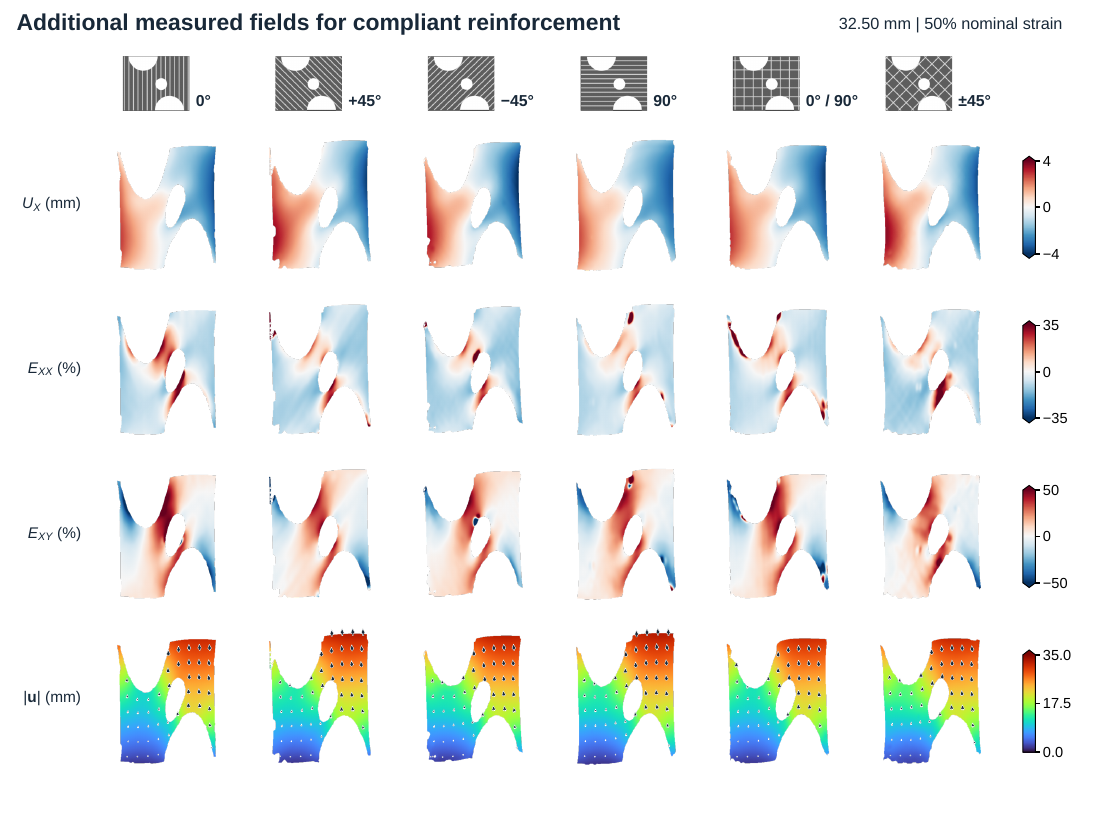}
\caption{\textbf{Additional measured fields of Elastosil composites at \qty{50}{\%} nominal strain: experimental results.} Columns show the 0\degc, +45\degc, $-45\degc$, 90\degc, 0\degc/90\degc and $\pm45\degc$ layouts. Transverse displacement $U_X$, Green--Lagrange strains $E_{XX}$ and $E_{XY}$, and displacement magnitude $|\mathbf u|$ are shown in the deformed configuration. Arrows indicate displacement direction and relative magnitude. Axial displacement, axial strain and maximum principal strain are shown alongside their numerical counterparts in Supplementary Fig.~\ref{fig:fieldsfit}.}
\label{fig:atlas}
\end{figure}

The full-field measurements at \qty{50}{\%} nominal strain show similar displacement and strain patterns for the six Elastosil configurations (Supplementary Figs.~\ref{fig:atlas} and \ref{fig:fieldsfit}). The composites can accommodate extension, transverse contraction and shear around the hole and edge cut-outs even when two families are present. The joint-fit model predicts that in the 0\degc/90\degc specimen, material lines along the transverse family have a predicted stretch below 0.9999 over \qty{82.58}{\%} of the reference area (Supplementary Fig.~\ref{fig:crossedfit}c). This is close to the \qty{82.96}{\%} predicted for the transverse single-family specimen. The corresponding fraction for the longitudinal family is only \qty{0.37}{\%}. These results illustrate why soft fibers are compatible with crossed architectures: the same deformation can extend material lines along one family and shorten them along the other.

\subsection*{Effective tetragonal strain energy}
For two equivalent orthogonal fiber families, we assume tetragonal
symmetry ($D_4$), a special case of orthotropy in which the material
response is invariant under interchanging the two fiber directions
\cite{Riemer2026,Klein2026}.
Let $\avec$ and $\bvec$ be orthogonal unit reference directions.
Following the invariant-based representation of anisotropic
hyperelasticity \cite{HolzapfelBook2000,Riemer2026,Klein2026},
we select the additional invariants
\begin{align}
 I_1^{\mathrm{tet}} &= |\F\avec|^2+|\F\bvec|^2, &
 I_3^{\mathrm{tet}} &= |\Hh\avec|^2+|\Hh\bvec|^2,\\
 I_8^{\mathrm{sq}} &= \left[\avec\cdot\mathbf C\bvec\right]^2,
\end{align}
where $\mathbf C=\F^{\mathrm{T}}\F$ and $\Hh=\operatorname{cof}\F$. The first two directional invariants sum the corresponding single-family quantities. The third characterizes the change in angle between the two fiber directions \cite{Merodio2006}. All three invariants are unchanged by interchanging or reversing the fiber directions, as required by tetragonal symmetry. We select the reduced invariant set
\begin{equation}
 \mathcal I_4=\{I_1^{\mathrm{iso}},I_2^{\mathrm{iso}},I_1^{\mathrm{tet}},I_3^{\mathrm{tet}},I_8^{\mathrm{sq}}\}.
\end{equation}
As in the main Methods, $\mathcal I_4$ denotes the selected invariants rather than a complete integrity basis; the subscript links the set to $D_4$. We approximate the crossed composite by this effective symmetry, rather than resolving the individual fibers through the thickness. The strain energy is
\begin{equation}
 \Psi(\F;\boldsymbol\eta)=\sum_{I_\alpha\in\mathcal I_4}\psi_\alpha(I_\alpha).
\end{equation}
We use the same spline representation and constraints as in the main Methods. Each strain energy function is convex and nondecreasing, including outside the fitted invariant intervals, where we extrapolate linearly with the respective boundary slopes. We set $\psi_\alpha(I_\alpha(\I))=0$ for each contribution so that the total strain energy vanishes in the undeformed configuration. The reference invariant values are 3 for the isotropic terms, 2 for the tetragonal norm terms and 0 for $I_8^{\mathrm{sq}}$. With the reference slopes defined as $h_\alpha=\psi'_\alpha(I_\alpha(\I))$, the stress-free reference condition for two families is
\begin{equation}
 h_{I_1^{\mathrm{tet}}}-h_{I_3^{\mathrm{tet}}}=0.
\end{equation}
The hydrostatic reference stress is removed by the pressure multiplier. The first derivative of $I_8^{\mathrm{sq}}$ vanishes at $\F=\I$ because the reference directions are orthogonal. The norm-based contributions are polyconvex because their invariants are convex functions of $\F$ or $\Hh$ and the strain energy functions are convex and nondecreasing. The coupling invariant $I_8^{\mathrm{sq}}$ respects the material symmetry but is not generally convex in $\F$; polyconvexity of the full tetragonal strain energy is therefore not guaranteed by these constraints.

\subsection*{One strain energy describes both crossed orientations}
\begin{figure}[!htbp]
\centering
\includegraphics[width=\linewidth]{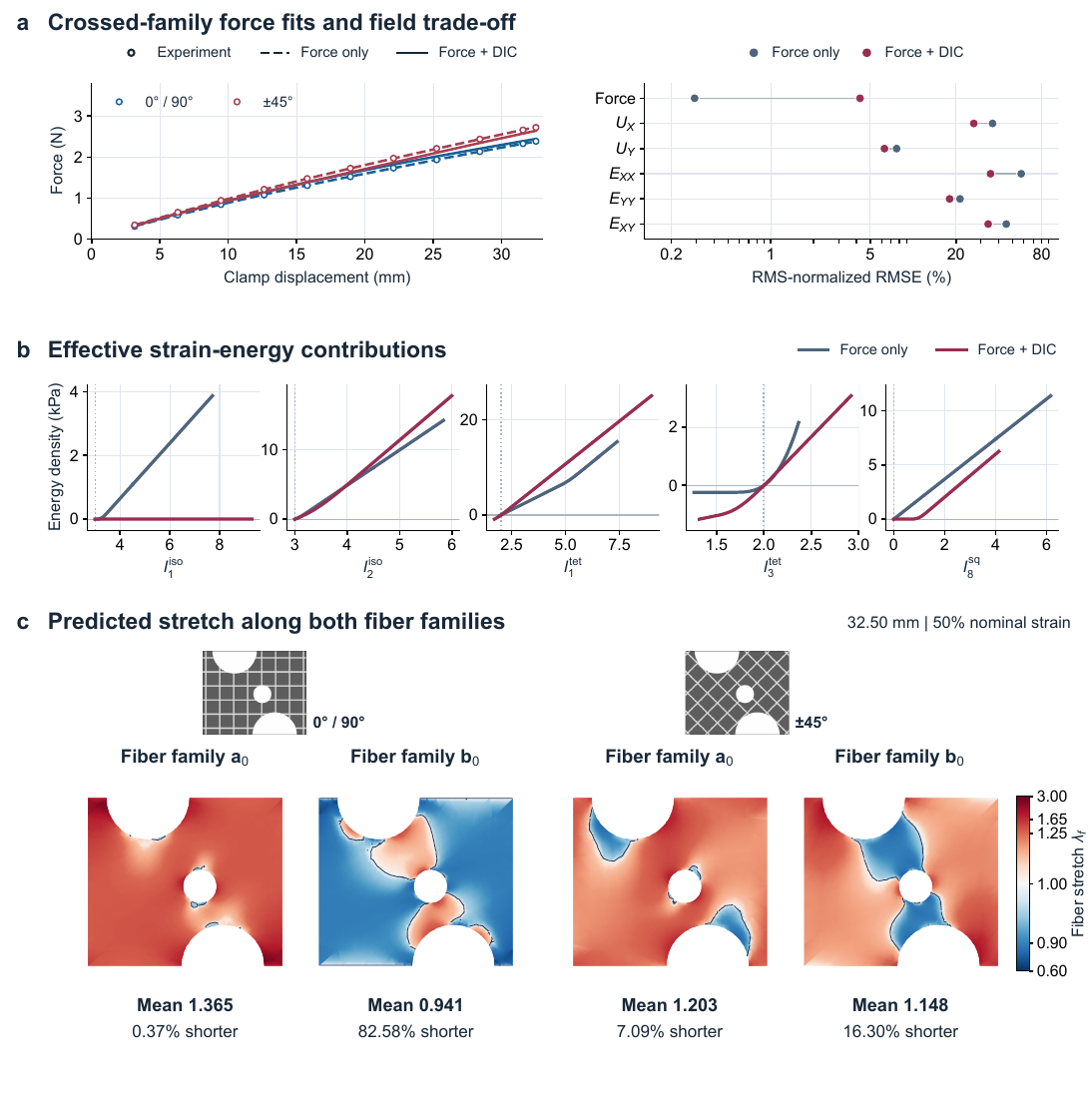}
\caption{\textbf{Constitutive identification and predicted fiber stretch in crossed-family Elastosil: computational results.} \textbf{a}, Measured forces at the calibration states and predictions from the force-only and joint force--DIC fits
(left); RMS-normalized errors on a logarithmic scale (right). \textbf{b}, Strain energy contributions of the five selected invariants for both fits.
\textbf{c}, Joint-fit predictions of fiber stretch at \qty{32.5}{\milli\meter} clamp displacement (\qty{50}{\%} nominal strain) in the reference configuration, evaluated separately along $\avec$ and $\bvec$ for both crossed-family configurations. Blue outlines mark regions with $\lambda_{\mathrm f}<0.9999$. The mean stretch and the reference-area fraction below this threshold are reported beneath each map. The single-family strain energy contributions and stretch maps are given in Fig.~5 of the main paper.}
\label{fig:crossedfit}
\end{figure}

\begin{figure}[!htbp]
\centering
\includegraphics[width=1\linewidth]{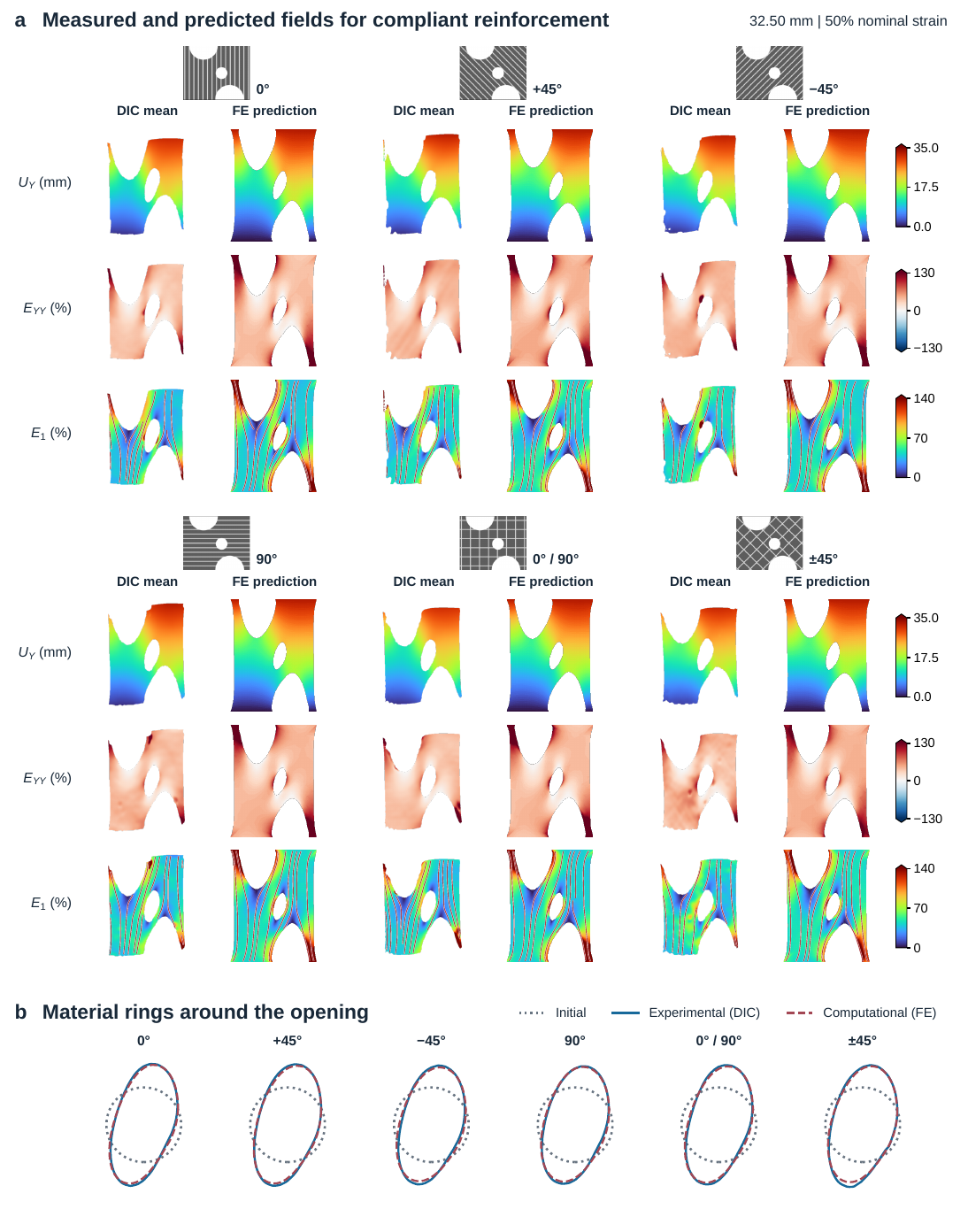}
\caption{\textbf{Measured and predicted Elastosil fields at \qty{50}{\%} nominal strain: computational results.} \textbf{a}, DIC means and joint-fit FE fields for all six architectures at \qty{32.5}{\milli\meter} clamp displacement. Rows show axial displacement $U_Y$, axial Green--Lagrange strain $E_{YY}$ and maximum in-plane principal strain $E_1$. The principal stretch lines follow the local directions of maximum stretch in the deformed configuration. \textbf{b}, Initial, measured and predicted contours of a material ring with an initial radius of \qty{11}{\milli\meter}. The ring tracks the material surrounding the hole, not its free boundary.}
\label{fig:fieldsfit}
\end{figure}

We identify a separate coefficient vector $\boldsymbol \eta$ for the crossed composite, shared by both orientations, using the same force-only and joint force--DIC calibration procedures as for the single-family systems (Supplementary Fig.~\ref{fig:crossedfit}a). The joint fit decreases the RMS-normalized error of $E_{XX}$ from 57.5 to \qty{35.0}{\%}, while increasing the force error from 0.3 to \qty{4.2}{\%}. The force $R^2$ of the joint fit is 0.990 (Supplementary Table~1). For the 0\degc/90\degc layout, the $E_{XX}$ coefficient of determination increases from 0.283 to 0.799 (Supplementary Table~2). The joint fit captures the deformation patterns at \qty{50}{\%} nominal strain, with local differences near the hole and edge cut-outs (Supplementary Fig.~\ref{fig:fieldsfit}). The isotropic part of the joint strain energy is predominantly dependent on $I_2^{\mathrm{iso}}$, with nonzero tetragonal and coupling contributions (Supplementary Fig.~\ref{fig:crossedfit}b). This highlights the importance of $I_2^{\mathrm{iso}}$ in soft materials \cite{Kuhl2024I2}. The results show that the full-field measurements remain important when a second family changes the symmetry of the effective material. They do not establish uniqueness of the fitted strain energy, as discussed in \cite{Moreno2027Splines}.

\suppsection{Supplementary Note 2. Incompressible plane stress}
Let $\mathbf X=[X,Y]^{\mathrm{T}}$ be the in-plane reference coordinate and $\mathbf u(\mathbf X)$ the in-plane displacement. As in the main Methods, $\Ftwo=\I_2+\nabla_{XY}\mathbf u$ denotes the in-plane deformation gradient, with $\I_2$ the two-dimensional identity tensor. The three-dimensional deformation gradient is denoted by $\F$. We set $d=\det\Ftwo>0$, $n=\Ftwo:\Ftwo$ and $g=d^{-2}$. We assume no transverse shear and determine the thickness stretch from incompressibility, giving
\begin{equation}
 \F=\begin{bmatrix}\Ftwo&\mathbf 0\\\mathbf 0^{\mathrm{T}}&d^{-1}\end{bmatrix},\qquad
 \Hh=\operatorname{cof}\F=\begin{bmatrix}d^{-1}\operatorname{cof}\Ftwo&\mathbf 0\\\mathbf 0^{\mathrm{T}}&d\end{bmatrix}.
\end{equation}
Using the in-plane components of the unit reference fiber directions $\avec$ and $\bvec$, the reduced invariants are
\begin{align}
 I_1^{\mathrm{iso}}&=n+g, & I_2^{\mathrm{iso}}&=d^2+ng,\\
 I_1^{\mathrm{ti}}&=|\Ftwo\avec|^2, & I_2^{\mathrm{ti}}&=g|[\operatorname{cof}\Ftwo]\avec|^2,\\
 I_1^{\mathrm{tet}}&=n, & I_3^{\mathrm{tet}}&=ng,\\
 I_8^{\mathrm{sq}}&=\left[[\Ftwo\avec]\cdot[\Ftwo\bvec]\right]^2.
\end{align}
The tetragonal sums simplify because the two reference directions form an orthonormal basis of the plane. At $J=1$, the first Piola--Kirchhoff stress is $\mathbf P=\partial\Psi/\partial\F-p\F^{-\mathrm T}$. The traction-free thickness faces impose $P_{33}=0$, which gives $p=d^{-1}\partial\Psi/\partial F_{33}$. Equivalently, differentiating the reduced strain energy
\begin{equation}
 \widehat\Psi(\Ftwo)=\Psi(\operatorname{diag}(\Ftwo,d^{-1}))
\end{equation}
accounts for the dependence of the thickness stretch on $\Ftwo$ and gives the in-plane nominal stress. As in the main Methods, let $\Omega_0$ denote the reference midsurface, $t_0$ the reference thickness and $V_0$ the space of admissible in-plane test functions vanishing on the grips. The weak form of equilibrium reads
\begin{equation}
 \mathcal R(\mathbf u;\delta\mathbf u)=\int_{\Omega_0}t_0\frac{\partial\widehat\Psi}{\partial\Ftwo}:\nabla_{XY}\delta\mathbf u\,\mathrm{d}A=0\qquad\forall ~   \delta\mathbf u\in V_0.
\end{equation}

\begin{figure}[!htbp]
\centering
\includegraphics[width=0.95\linewidth]{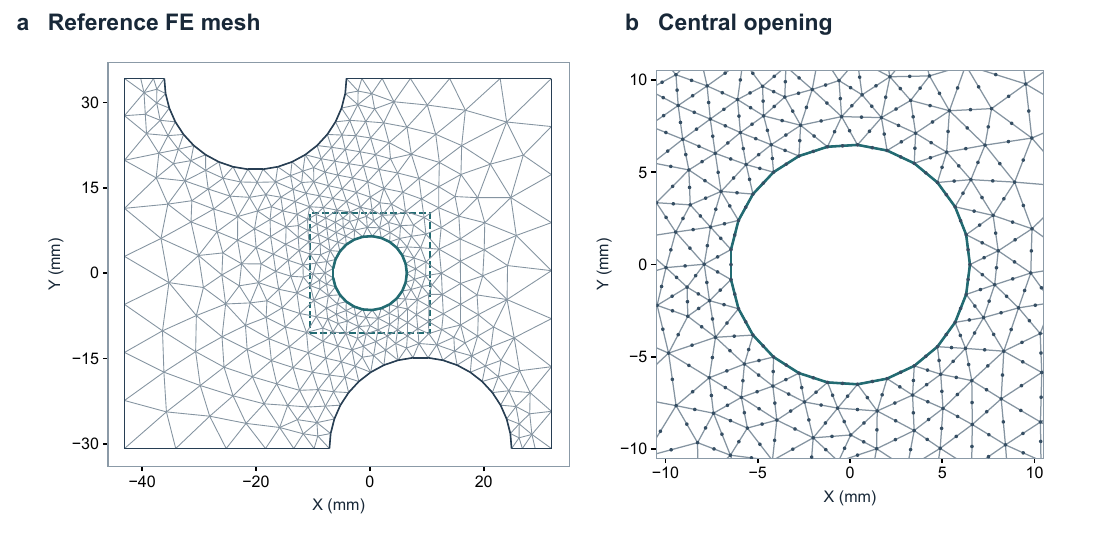}
\caption{\textbf{Finite-element mesh for the plane-stress tensile problem.}
\textbf{a}, Reference mesh with 739 quadratic triangles and 1,575 displacement nodes. \textbf{b}, Detail of the central hole. Dots mark quadratic interpolation nodes.}
\label{fig:mesh}
\end{figure}

The mesh is a common one and has 739 quadratic triangles and 1,575 nodes (3,150 scalar displacement degrees of freedom), with nominal thickness $t_0 = \qty{3}{\milli\meter}$. The circular hole of \qty{13}{\milli\meter} diameter is discretized by 25 segments (Supplementary Fig.~\ref{fig:mesh}).

\suppsection{Supplementary Note 3. Reconstruction of numerical strain fields}
The outer centers of the $5\times5$ DIC strain window span 40 pixels. Including the subset gives a nominal effective gauge of 61 pixels. The center-to-center span corresponds to approximately \qty{2.9}{\milli\meter} for Elastosil
and \qty{3.4}{\milli\meter} for TPU/Ecoflex.

To compare numerical and measured strains over the same spatial window, we sample the finite-element displacement at the 25 points of the DIC window.
For component $i\in\{X,Y\}$, let $\Delta X_j,\Delta Y_j$ denote the offsets from the window center $\mathbf X_0$. The bilinear fit uses the row vector
$\mathbf m_j=[1,\Delta X_j,\Delta Y_j,\Delta X_j\Delta Y_j]$ and coefficient vector
$\mathbf q_i=[a_i,b_i,c_i,d_i]^{\mathrm{T}}$:
\begin{equation}
 \mathbf q_i=
 \underset{\mathbf q\in\mathbb R^4}{\operatorname{argmin}}
 \sum_{j=1}^{25}
 \left[\mathbf m_j\mathbf q-u_i(\mathbf X_j)\right]^2.
\end{equation}
The derivatives $b_i,c_i$ at the window center give the reconstructed deformation gradient and strain,
\begin{equation}
 \Ftwo^{\mathrm{obs}}=
 \begin{bmatrix}
 1+b_X&c_X\\
 b_Y&1+c_Y
 \end{bmatrix},\qquad
 \mathbf E_{2\mathrm D}^{\mathrm{obs}}=
 \frac12\left[
 \left(\Ftwo^{\mathrm{obs}}\right)^{\mathrm{T}}
 \Ftwo^{\mathrm{obs}}-\I_2\right].
\end{equation}
We include a strain window in the residual only if all 25 numerical displacement values and the corresponding experimental strain are valid.

\suppsection{Supplementary Note 4. Quantification of deformation fields}
\subsection*{Principal strains and stretch lines}
The maximum in-plane principal Green--Lagrange strain is
\begin{equation}
 E_1=\frac12[E_{XX}+E_{YY}]+\sqrt{\frac14[E_{XX}-E_{YY}]^2+E_{XY}^2}.
\end{equation}
We compute the corresponding unit eigenvector $\mathbf N_1$ of the in-plane Green--Lagrange strain tensor and map it to the deformed configuration as
\begin{equation}
 \mathbf n_1=\frac{\Ftwo\mathbf N_1}{|\Ftwo\mathbf N_1|}.
\end{equation}
We integrate this direction field to obtain the principal stretch lines. To quantify strain concentration and shear, we report the 95th percentile of $E_1$ and the mean of $|E_{XY}|$ at approximately \qty{20}{\%} nominal strain (\qty{12.62}{\milli\meter} clamp displacement for Elastosil and \qty{12.68}{\milli\meter} for TPU/Ecoflex).

\subsection*{Deformation of the material ring}
To quantify the elongation of the material ring, we sample $N=180$ equally spaced points on a reference circle of radius \qty{11}{\milli\meter} centered on the hole. Using piecewise-linear barycentric interpolation of the mean measured or FE displacement field, we map these points to the deformed configuration as
\begin{equation}
 \mathbf x_i=\mathbf X_i+\mathbf u(\mathbf X_i).
\end{equation}
To quantify the elongation of the deformed ring, we compute the covariance matrix
\begin{equation}
 \mathbf M=\frac{1}{N-1}\sum_{i=0}^{N-1}
 [\mathbf x_i-\bar{\mathbf x}]
 \otimes[\mathbf x_i-\bar{\mathbf x}],
\end{equation}
where $\bar{\mathbf x}$ is the centroid of the deformed ring. The apparent axis ratio is $a/b=\sqrt{\mu_1/\mu_2}$, where $\mu_1\geq\mu_2$ are the eigenvalues of $\mathbf M$. For comparison, we translate the contours to a common center in Fig.~4d of the main paper and Supplementary Fig.~\ref{fig:fieldsfit}b. The contours characterize the deformation of material surrounding the hole, not the hole itself.

\suppsection{Supplementary Note 5. Constitutive identification}
\subsection*{Loss function}
For each orientation $e$, loading step $k$ and observed quantity $q$, we define the normalized mean squared residual
\begin{equation}
 \ell_{q,ek}=\frac{1}{|\mathcal M_{q,ek}|}\sum_{i\in\mathcal M_{q,ek}}\left[\frac{q^{\mathrm{FE}}_{eki}-q^{\mathrm{exp}}_{eki}}{s_{q,e}}\right]^2,
\end{equation}
where $\mathcal M_{q,ek}$ contains valid paired observations (a single observation for the reaction force). The normalization $s_{q,e}$ is the experimental RMS of quantity $q$ across all selected loading steps. The joint objective assigns equal weights to the reaction force and the DIC observations, with the latter divided equally between displacement and strain:
\begin{equation}
 \mathcal L=\frac1{N_e}\sum_e\frac1{N_k^{(e)}}\sum_k\bigg[\ell_{F,ek}+\frac{\ell_{U_X,ek}+\ell_{U_Y,ek}}4+\frac{\ell_{E_{XX},ek}+\ell_{E_{YY},ek}+\ell_{E_{XY},ek}}6\bigg].
\end{equation}
Here, $N_e$ and $N_k^{(e)}$ denote the number of orientations and selected loading steps per orientation, respectively. The force-only objective retains only $\ell_{F,ek}$. This dimensionless objective differs from the errors reported across all calibration steps and orientations in Fig.~4b of the main paper and Supplementary Table~1.

\subsection*{Material constraints}
On fixed spline domains, the reference slope
\begin{equation}
 h_\alpha=c_\alpha+\sum_j\beta_{\alpha j}
 \int_{s_{\alpha,-}}^{I_\alpha(\I)}
 B_{\alpha j}(t)\,\mathrm{d}t
\end{equation}
is linear in the coefficient vector $\boldsymbol\eta$.
Apart from hydrostatic terms, the first Piola stress at
$\F=\I$ reduces to
\begin{equation}
 2[h_{I_1^{\mathrm{ti}}}-h_{I_2^{\mathrm{ti}}}]
 \avec\otimes\avec
\end{equation}
for one fiber family and
\begin{equation}
 2[h_{I_1^{\mathrm{tet}}}-h_{I_3^{\mathrm{tet}}}]
 [\avec\otimes\avec+\bvec\otimes\bvec]
\end{equation}
for two orthogonal families.
The admissible set of coefficients $\mathcal C$ is thus defined by
\begin{equation}
 \beta_{\alpha j}\geq0,\qquad c_\alpha\geq0,\qquad
 \begin{cases}
 h_{I_1^{\mathrm{ti}}}=h_{I_2^{\mathrm{ti}}}
 & \text{one family},\\
 h_{I_1^{\mathrm{tet}}}=h_{I_3^{\mathrm{tet}}}
 & \text{two families}.
 \end{cases}
\end{equation}

\subsection*{Spline-domain adaptation}
The invariant ranges sampled by the finite-element solutions depend on the material parameters. We alternate between identifying $\boldsymbol\eta$ on fixed spline domains $\mathcal D_\alpha=[I_\alpha^-,I_\alpha^+]$ and adapting these domains to the invariant extrema sampled across orientations and loading steps. The sampled intervals are padded by \qty{5}{\%}; domains expand immediately and contract with a relaxation factor of 0.75. When a domain changes, we project the previous first and second derivatives of the strain energy onto the new basis, subject to the material constraints, with a relative curvature weight of 0.25.

\subsection*{Constrained Gauss--Newton identification}
On fixed spline domains, the FEMU objective takes the least-squares form $\mathcal L(\boldsymbol\eta)=\|\mathbf r(\boldsymbol\eta)\|_2^2$, where $\mathbf r$ collects the force and field residuals with their weights and normalization. The discrete states $\mathbf w_{ek}$ are implicit functions of $\boldsymbol\eta$. Differentiation of equilibrium yields
\begin{equation}
 \frac{\partial\mathbf R_{ek}}{\partial\mathbf w_{ek}}\frac{\mathrm{d}\mathbf w_{ek}}{\mathrm{d}\boldsymbol\eta}=-\frac{\partial\mathbf R_{ek}}{\partial\boldsymbol\eta},
\end{equation}
from which we assemble the residual Jacobian $\mathbf G=\mathrm{d}\mathbf r/\mathrm{d}\boldsymbol\eta$ \cite{Wiesheier2026V}. We use the Gauss--Newton Hessian approximation $2\mathbf G^{\mathrm{T}}\mathbf G$. At iteration $m$, the parameter increment solves
\begin{equation}
\begin{aligned}
 \underset{\Delta\boldsymbol\eta}{\operatorname{minimize}}\quad &\|\mathbf r^m+\mathbf G^m\Delta\boldsymbol\eta\|_2^2,\\
 \text{subject to}\quad &\boldsymbol\eta^m+\Delta\boldsymbol\eta\in\mathcal C,\\
 &\|\mathbf S^{-1}\Delta\boldsymbol\eta\|_\infty\leq\rho^m.
\end{aligned}
\end{equation}
The diagonal matrix $\mathbf S$ scales the parameters and $\rho^m$ is the trust-region radius. We solve the quadratic subproblem by sequential least-squares programming (SLSQP), followed by least-squares refinement on the active constraints. The ratio of actual to predicted objective reduction controls acceptance and trust-region adjustment.

\subsection*{Optimizer comparison}
Preliminary calibrations with SciPy's \texttt{trust-constr} optimizer often required many iterations, motivating the development of a dedicated optimizer that exploits the least-squares structure of the inverse problem.
We benchmark our constrained Gauss--Newton algorithm against \texttt{trust-constr} with analytical gradients and BFGS Hessian updates for the joint single-family Elastosil fit with 24 parameters. We compare adaptive and fixed spline domains using identical initial coefficients, observations, FE models and material
constraints within each protocol. At comparable objective values, Gauss--Newton is 3.9 and 11.2 times faster for adaptive and fixed domains, respectively
(Supplementary Table~4). All forward plane-stress FE problems converged successfully
throughout the optimization runs for both algorithms.

\subsection*{Nonnegativity of the strain energy}
Some directional contributions become negative below their reference invariant values. This does not imply a negative total strain energy. Incompressibility ($J=1$) implies that the three principal stretches have unit product. The singular values of the cofactor also have unit product. The arithmetic--geometric mean inequality therefore gives $I_1^{\mathrm{iso}}\geq3$ and $I_2^{\mathrm{iso}}\geq3$. Both isotropic contributions are nondecreasing and vanish at 3, so they are individually nonnegative.

For one family, let $x=I_1^{\mathrm{ti}}$, $y=I_2^{\mathrm{ti}}$, $f=\psi_{I_1^{\mathrm{ti}}}$ and $g=\psi_{I_2^{\mathrm{ti}}}$. The reference conditions give $f(1)=g(1)=0$ and $f'(1)=g'(1)=h_*\geq0$. The cofactor identity $\F^{\mathrm{T}}\Hh=J\I$ yields
\begin{equation}
 [\F\avec]\cdot[\Hh\avec]=1\quad\Longrightarrow\quad xy\geq1\quad\Longrightarrow\quad x+y\geq2.
\end{equation}
Convexity bounds each contribution from below by its tangent at the reference invariant. Hence
\begin{equation}
 f(x)+g(y)\geq h_*[x-1]+h_*[y-1]=h_*[x+y-2]\geq0.
\end{equation}
For two orthogonal families the same inequality applies to each direction separately, giving $I_1^{\mathrm{tet}}+I_3^{\mathrm{tet}}\geq4$. The corresponding spline contributions vanish at 2 and have equal nonnegative reference slopes, so their sum is again nonnegative by the same tangent argument. The coupling invariant $I_8^{\mathrm{sq}}\geq0$ has a nondecreasing contribution that vanishes at zero. Consequently, $\Psi(\F)\geq\Psi(\I)=0$ for both symmetry classes on incompressible deformations because the linear extrapolation with the respective boundary slopes preserves convexity and monotonicity outside the fitted intervals. Requiring every directional contribution to be nonnegative separately would unnecessarily restrict the calibration. Nonnegativity of the total strain energy does not establish material stability.

\suppsection{Supplementary Note 6. Host--patch model and additional numerical results}
The host is a $100\times80\times2.5$ mm$^3$ neo-Hookean solid containing a through-opening of radius $\sqrt{10}\,\unit{mm}$. The patch has radius $\sqrt{10}+8\,\unit{mm}$ and thickness \qty{1}{\milli\meter} in the bonded configuration. We use host shear moduli of 4.5 and \qty{72}{\kilo\pascal} for the Elastosil and TPU/Ecoflex series, respectively. The host is initially relaxed; the outer faces are clamped and a normal Winkler restoring traction $t_z=-k_zu_z$, with $k_z = \qty{0.015}{\newton\per\cubic\milli\meter}$, acts on the underside \cite{Dillard2018}. Perfect bonding is represented by displacement continuity. The patch uses the joint force--DIC strain energy unchanged. Its total deformation gradient is $\F_{\mathrm{patch}}=\F_{\mathrm{inc}} \operatorname{diag}(\lambda_{\mathrm p},\lambda_{\mathrm p},\lambda_{\mathrm p}^{-2})$, with $\lambda_{\mathrm p}=1.3$, while $\F_{\mathrm{host}}=\F_{\mathrm{inc}}$. The full three-dimensional release uses mixed quadratic-displacement and linear-pressure finite elements (8,263 tetrahedra and 43,312 mixed degrees of freedom).

At the host mid-plane (\qty{1.25}{\milli\meter} below the patch) and near-surface plane (\qty{0.10}{\milli\meter} below), we track a material circle of 180 points with an initial radius of $\sqrt{10}+0.10 \, \unit{mm}$ and evaluate four opposing probes along and across the first fiber family. For a unit direction $\mathbf n$, the projected diameter is $D(\mathbf n)=[\mathbf x^+-\mathbf x^-]\cdot\mathbf n$.
Its percentage reduction is
\begin{equation}
 C(\mathbf n)=100\left[1-\frac{D(\mathbf n)}{D_0}\right].
\end{equation}
We denote the diameter reductions along and perpendicular to the first fiber family by $C_\parallel$ and $C_\perp$, respectively. Their difference $C_\parallel-C_\perp$ quantifies the directional contrast in closure.

For the area measure, we add the displacement of the offset circle to the nominal circular opening boundary and evaluate the area of the resulting polygon. The percentage area reduction is
\begin{equation}
 C_{\mathrm A}=100\left[1-\frac{A}{A_0}\right].
\end{equation}
Here, $D_0$ and $A_0$ are the initial diameter and area, respectively. We compute the apparent axis ratio $a/b$ of the reconstructed opening using the covariance-based measure introduced in Supplementary Note~4.

The two crossed-family Elastosil patches extend the demonstration in the main paper to the tetragonal strain energy (Supplementary Table~3). The single-family closure contours and mid-plane metrics are shown in Fig.~6 of the main paper. The single-family Elastosil patches give mid-plane apparent opening axis ratios of 1.054--1.068, while the two crossed-family patches give 1.007. For the crossed patches, the projected diameters along the two families decrease by almost the same amount, with a difference of at most 0.41 percentage points at the mid-plane. The opening-area reduction is approximately \qty{54.7}{\%} for the single-family patches and \qty{56.4}{\%} for the crossed patches. Thus two equivalent orthogonal directions of reinforcement give nearly circular closure in this example. The directionality is stronger in the single-family TPU/Ecoflex simulations, with axis ratios of 1.181--1.191. Near the surface, the directional closure contrast is 13.04--13.79 percentage points for TPU/Ecoflex and 2.76--3.50 points for single-family Elastosil; the area reductions are smaller than at the mid-plane.

\clearpage
\suppsection{Supplementary tables}

\noindent\begin{minipage}{\linewidth}
\stablecaption{\textbf{Agreement with calibration data across orientations.} $R^2$ (top) and RMS-normalized error in percent (bottom) on the paired force and field observations at the calibration steps. For the force-only fit, field errors are evaluated against the available DIC data, which are not used in that calibration. Joint refers to fitting forces, displacements and strains.}
\begin{center}
\footnotesize
\begin{adjustbox}{max width=\linewidth}
\begin{tabular}{llrrrrrr}\toprule
Material and symmetry & Fit & Force & $U_X$ & $U_Y$ & $E_{XX}$ & $E_{YY}$ & $E_{XY}$\\\midrule
\multicolumn{8}{l}{$R^2$}\\
Elastosil $D_\infty$ & Force & 1.0000 & 0.9016 & 0.9937 & 0.7878 & 0.9405 & 0.9151\\
 & Joint & 0.9982 & 0.9152 & 0.9937 & 0.8440 & 0.9449 & 0.9182\\
Elastosil $D_4$ & Force & 1.0000 & 0.8673 & 0.9845 & 0.5118 & 0.8793 & 0.7930\\
 & Joint & 0.9900 & 0.9277 & 0.9895 & 0.8190 & 0.9136 & 0.8848\\
TPU/Ecoflex $D_\infty$ & Force & 0.9637 & 0.6118 & 0.9423 & 0.4739 & 0.7321 & 0.7044\\
 & Joint & 0.9308 & 0.7776 & 0.9535 & 0.7478 & 0.7571 & 0.7332\\\midrule
\multicolumn{8}{l}{RMS-normalized error (\%)}\\
Elastosil $D_\infty$ & Force & 0.2 & 31.0 & 5.0 & 38.4 & 15.0 & 28.7\\
 & Joint & 1.8 & 28.8 & 5.0 & 32.9 & 14.5 & 28.2\\
Elastosil $D_4$ & Force & 0.3 & 36.1 & 7.7 & 57.5 & 21.3 & 45.1\\
 & Joint & 4.2 & 26.7 & 6.3 & 35.0 & 18.1 & 33.7\\
TPU/Ecoflex $D_\infty$ & Force & 9.4 & 62.3 & 14.8 & 64.7 & 39.2 & 54.3\\
 & Joint & 13.0 & 47.1 & 13.3 & 44.8 & 37.3 & 51.6\\\bottomrule
\end{tabular}
\end{adjustbox}
\end{center}
\end{minipage}
\medskip

\noindent\begin{minipage}{\linewidth}
\stablecaption{\textbf{$R^2$ for individual fiber orientations.} Values are calculated over all calibration steps.}
\begin{center}
\footnotesize
\begin{adjustbox}{max width=\linewidth}
\begin{tabular}{lllrrrrrr}\toprule
Material and symmetry & Fit & Orientation & Force & $U_X$ & $U_Y$ & $E_{XX}$ & $E_{YY}$ & $E_{XY}$\\\midrule
Elastosil $D_\infty$ & Force & $0^\circ$ & 1.000 & 0.895 & 0.996 & 0.823 & 0.946 & 0.938\\
 & & $+45^\circ$ & 1.000 & 0.902 & 0.991 & 0.770 & 0.937 & 0.937\\
 & & $-45^\circ$ & 1.000 & 0.937 & 0.994 & 0.786 & 0.943 & 0.832\\
 & & $90^\circ$ & 1.000 & 0.857 & 0.995 & 0.729 & 0.935 & 0.916\\
 & Joint & $0^\circ$ & 0.996 & 0.893 & 0.994 & 0.824 & 0.943 & 0.938\\
 & & $+45^\circ$ & 0.999 & 0.945 & 0.993 & 0.873 & 0.951 & 0.939\\
 & & $-45^\circ$ & 0.999 & 0.930 & 0.995 & 0.846 & 0.945 & 0.863\\
 & & $90^\circ$ & 0.999 & 0.878 & 0.993 & 0.824 & 0.938 & 0.916\\\midrule
Elastosil $D_4$ & Force & $0^\circ/90^\circ$ & 1.000 & 0.791 & 0.989 & 0.283 & 0.902 & 0.786\\
 & & $\pm45^\circ$ & 1.000 & 0.948 & 0.980 & 0.678 & 0.858 & 0.803\\
 & Joint & $0^\circ/90^\circ$ & 0.990 & 0.906 & 0.994 & 0.799 & 0.945 & 0.875\\
 & & $\pm45^\circ$ & 0.989 & 0.951 & 0.984 & 0.829 & 0.884 & 0.899\\\midrule
TPU/Ecoflex $D_\infty$ & Force & $0^\circ$ & 0.970 & -1.169 & 0.966 & 0.223 & -0.669 & 0.758\\
 & & $+45^\circ$ & 0.908 & 0.673 & 0.886 & 0.288 & 0.791 & -0.012\\
 & & $-45^\circ$ & 0.975 & 0.520 & 0.964 & -0.076 & 0.788 & 0.500\\
 & Joint & $0^\circ$ & 0.915 & -1.022 & 0.964 & 0.272 & -0.462 & 0.771\\
 & & $+45^\circ$ & 0.850 & 0.811 & 0.920 & 0.732 & 0.845 & 0.186\\
 & & $-45^\circ$ & 0.988 & 0.816 & 0.972 & 0.721 & 0.710 & 0.553\\\bottomrule
\end{tabular}
\end{adjustbox}
\end{center}
\end{minipage}
\medskip

\noindent\begin{minipage}{\linewidth}
\stablecaption{\textbf{Directional and area closure at two depths.}
The diameter reductions $C_{\parallel}$ and $C_{\perp}$ and the area reduction $C_{\mathrm{A}}$ are given in percent. The directional contrast $C_{\parallel}-C_{\perp}$ is given in percentage points (pp). The apparent axis ratio $a/b$ characterizes the reconstructed opening.}
\begin{center}
\footnotesize
\begin{adjustbox}{max width=\linewidth}
\begin{tabular}{llrrrrrr}\toprule
Material and symmetry & Angle & $C_\parallel$ (\%) & $C_\perp$ (\%) & Contrast (pp) & Area (\%) & $a/b$\\\midrule
\multicolumn{7}{l}{Mid-plane (\qty{1.25}{\milli\meter} below patch)}\\
Elastosil $D_\infty$ & $0^\circ$ & 33.89 & 29.41 & 4.48 & 54.67 & 1.068\\
 & $45^\circ$ & 33.70 & 29.59 & 4.12 & 54.68 & 1.062\\
 & $90^\circ$ & 33.48 & 29.86 & 3.62 & 54.68 & 1.054\\
Elastosil $D_4$ & $0^\circ/90^\circ$ & 33.09 & 32.68 & 0.41 & 56.38 & 1.007\\
 & $\pm45^\circ$ & 32.92 & 32.92 & -0.00 & 56.38 & 1.007\\
TPU/Ecoflex $D_\infty$ & $0^\circ$ & 20.37 & 5.37 & 15.00 & 25.39 & 1.191\\
 & $45^\circ$ & 20.16 & 5.44 & 14.71 & 25.30 & 1.187\\
 & $90^\circ$ & 19.95 & 5.71 & 14.25 & 25.26 & 1.181\\\midrule
\multicolumn{7}{l}{Near surface (\qty{0.10}{\milli\meter} below patch)}\\
Elastosil $D_\infty$ & $0^\circ$ & 22.13 & 18.63 & 3.50 & 37.76 & 1.045\\
 & $45^\circ$ & 21.99 & 18.88 & 3.11 & 37.77 & 1.041\\
 & $90^\circ$ & 21.76 & 19.00 & 2.76 & 37.77 & 1.037\\
Elastosil $D_4$ & $0^\circ/90^\circ$ & 21.51 & 21.13 & 0.38 & 39.12 & 1.004\\
 & $\pm45^\circ$ & 21.28 & 21.33 & -0.05 & 39.12 & 1.004\\
TPU/Ecoflex $D_\infty$ & $0^\circ$ & 16.14 & 2.35 & 13.79 & 18.91 & 1.165\\
 & $45^\circ$ & 15.90 & 2.53 & 13.37 & 18.83 & 1.161\\
 & $90^\circ$ & 15.67 & 2.63 & 13.04 & 18.78 & 1.155\\\bottomrule
\end{tabular}
\end{adjustbox}
\end{center}
\end{minipage}
\medskip

\noindent\begin{minipage}{\linewidth}
\stablecaption{\textbf{Optimizer comparison.}
Joint single-family Elastosil calibration. Iterations and calibration
times include all optimization blocks; times also include worker
initialization, domain updates and final diagnostics.}
\begin{center}
\footnotesize
\begin{tabular}{llrrr}
\toprule
Domains & Optimizer & Objective & Iterations & Time (s)\\
\midrule
Adaptive & Gauss--Newton & 0.056977 & 57 & 57.5 \\
 & trust-constr & 0.056788 & 256 & 222.3 \\
Fixed & Gauss--Newton & 0.056752 & 15 & 16.0 \\
 & trust-constr & 0.056767 & 214 & 178.7 \\
\bottomrule
\end{tabular}
\end{center}
\end{minipage}

\clearpage
\suppsection{Supplementary movies}
All three movies show synchronized oblique cutaway views of the three-dimensional host--patch system and orthographic top views of the opening contour upon release of an equibiaxial patch pre-stretch of $\lambda_{\mathrm p}=1.3$. The patch and host are shown in teal and gray, respectively. The gray and red contours indicate the initial and deforming opening, respectively. The animations interpolate between initial and final finite-element configurations and do not represent physical time.\\

\noindent\textbf{Supplementary Movie 1 | Directional closure with single-family TPU/Ecoflex reinforcement ($D_\infty$).} Fibers aligned along $x$ induce pronounced directional closure, resulting in an elliptical opening.\\

\noindent\textbf{Supplementary Movie 2 | Closure with crossed-family Elastosil reinforcement ($D_4$).} Orthogonal fiber families along $x$ and $y$ produce nearly circular closure.\\

\noindent\textbf{Supplementary Movie 3 | Closure with single-family Elastosil reinforcement ($D_\infty$).} Fibers aligned along $x$ induce a comparatively weak directional preference in closure.

\end{document}